\documentclass[fleqn]{2023SCGE}
\newcommand{\hi}{\rm H\,{\textsc{i}}}

\providecommand{\farcm}{\mbox{$.\mkern-4mu^{\prime}$}}
\providecommand{\farcs}{\mbox{$.\!\!^{\prime\prime}$}}
\begin{document}

\ensubject{subject}

%%%%%%%%%%%%%%%%%%%%%%%%%%%%%%%%%%%%%%%%%%%%%%%%%%%%%%%
%%% Authors do not modify the information below
%%% ????????????????
%%% ??????????, ????????????{}, ???????????????????
%Letter to the Editor??Article%??????
\ArticleType{Article}%??Article
\SpecialTopic{}%???????
\Year{}
\Month{}
\Vol{}
\No{}
\DOI{}
\ArtNo{}
\ReceiveDate{}
\AcceptDate{}
%\OnlineDate{January 1, 2016}
%%%%%%%%%%%%%%%%%%%%%%%%%%%%%%%%%%%%%%%%%%%%%%%%%%%%%%%

%%% title: ????
%%%   \title{title}{title for citation}
\title{Deep FAST HI Observations of Low-Column-Density Gas across the Disk--Circumgalactic Medium Transition of NGC 3198}{Deep FAST HI Observations of Low-Column-Density Gas across the Disk--Circumgalactic Medium Transition of NGC 3198}

%%% Corresponding author: ???????
%%%   \author[number]{Full name}{{email@xxx.com}}
%%% General author: ???????
%%%   \author[number]{Full name}{}
% ORCID: 0000-0001-9472-2052
\author[1,2,3,\footnote{Corresponding authors (Fujia Li: \url{lifujia0928@gmail.com}; Enci Wang: \url{ecwang16@ustc.edu.cn}; Xu Kong: \url{xkong@ustc.edu.cn})}]{Fujia Li}{}
% ORCID: 0000-0003-1588-9394
\author[2,3,*]{Enci Wang}{}
% ORCID: 0000-0002-6593-8820
\author[4]{Jing Wang}{}
% ORCID: 0000-0002-2941-646X
\author[1]{Zhijie Qu}{}
% ORCID: 0000-0002-7660-2273
\author[2,3,*]{Xu Kong}{}
% ORCID: 0000-0002-2204-6558
\author[2,3]{Yu Rong}{}
% ORCID: 0000-0003-1632-2541
\author[2,3]{Hong-Xin Zhang}{}
% ORCID: 0000-0003-3010-7661
\author[1,5]{\\Di Li}{}
% ORCID: 0000-0002-9937-2351
\author[6,7]{Jie Wang}{}
% ORCID: 0000-0002-9937-2351
\author[6,7]{Chao-Wei Tsai}{}
% ORCID: 0000-0003-0062-4705
\author[6,7]{Chen Xu}{}
% ORCID: 0009-0000-7307-6362
\author[2,3]{Cheqiu Lyu}{}
% ORCID: 0000-0002-4250-2709
\author[4]{Xuchen Lin}{}
% ORCID: 0000-0002-5679-3447
\author[4]{Dong Yang}{}

%%% Author information for page head. ?¨¹?§Ö????????
%%% ??????????????, ??????????author???
\AuthorMark{Li F J}%\authorcr????????

%%% Authors for citation. ????????§Ö????????
%%% ??????????????, ??????????author???
\AuthorCitation{Li F J, Wang E C, Wang J, et al.}

%%% Address. ???
%%%   \address[number]{Address, City {\rm Postcode}, Country}
\address[1]{Department of Astronomy, Tsinghua University, Beijing 100084, China}
\address[2]{Department of Astronomy, University of Science and Technology of China, Hefei 230026, China}
\address[3]{School of Astronomy and Space Science, University of Science and Technology of China, Hefei 230026, China}
\address[4]{Kavli Institute for Astronomy and Astrophysics, Peking University, Beijing 100871, China}
\address[5]{New Cornerstone Science Laboratory, Department of Astronomy, Tsinghua University, Beijing 100084, People's Republic of China}
\address[6]{National Astronomical Observatories, Chinese Academy of Sciences, Beijing 100101, China}
\address[7]{School of Astronomy and Space Science, University of Chinese Academy of Sciences, Beijing 100049, China}

%\contributions{}%????????

%%% Abstract. ??
\abstract{We present deep pointed $\hi$ gas observations of the nearby spiral galaxy NGC 3198 with the Five-hundred-meter Aperture Spherical radio Telescope (FAST), designed to investigate the spatial distribution and kinematics of low-column-density $\hi$ gas.
Using the FAST 19-beam receiver in ON--OFF mode, we obtained 76 pointed spectra in four fields sampling the outer disk--circumgalactic medium (CGM) interface on both sides of NGC 3198, reaching a 3$\sigma$ column-density sensitivity of $\rm 1.6\times10^{17}\,cm^{-2}$ for a line width of 20 $\rm km\,s^{-1}$.
We compare the FAST spectra with beam-convolved HALOGAS observations and define the excess above the interferometer-recovered disk reference as the residual $\hi$ component.
This residual component provides a direct measure of diffuse and/or low-surface-brightness $\hi$ emission that is not fully recovered by interferometric observations.
It extends to a projected distance of $\sim 85$ kpc, with an estimated $\hi$ mass of $\sim10^9\,M_\odot$ based on the fitted spatial distribution, accounting for about 10\% of the total $\hi$ mass.
The radial $\hi$ profile shows no obvious sharp break, instead showing a continuous and gradual decline in column-density toward large projected distance.
The residual gas retains the approaching/receding velocity pattern of the rotating disk, but some detections deviate from the regular disk rotation and are shifted toward the systemic velocity.
These results support a gradual transition from the extended $\hi$ disk into the disk--CGM interface, providing a bridge between deep $\hi$ emission and absorption measurements of the CGM.
These pilot observations further highlight the potential of FAST for systematically probing low-column-density $\hi$ emission around nearby galaxies.}

\maketitle

%\tableofcontents%?????

%%%%%%%%%%%%%%%%%%%%%%%%%%%%%%%%%%%%%%%%%%%%%%%%%%%%%%%
%%% The main text. ???????
%???????????????????\cref{fig1}
%\twocolumn\onecolumn
%%%%%%%%%%%%%%%%%%%%%%%%%%%%%%%%%%%%%%%%%%%%%%%%%%%%%%%
\begin{multicols}{2}

\section{Introduction}

The circumgalactic medium (CGM) is a multiphase gaseous reservoir surrounding galaxies that connects the stellar disk and interstellar medium (ISM) to the larger-scale environment, and regulates the exchange of baryons through gas accretion, outflow, and recycling (e.g., \cite{Schaye2010,Lilly2013,Tumlinson2017,EWang2019,EWang2021,Faucher-Giguere2023}).
The observed cold-gas reservoirs in galaxies are generally insufficient to sustain continuous star formation over cosmic time without external gas supply, highlighting the importance of gas accretion and recycling in a quasi-equilibrium baryon cycle \cite{Sancisi2008,Walter2020,Saintonge2022}.
Inflowing gas may cool from a hot halo or accrete in colder structures, while feedback and environmental effects can transport gas and metals from the disk into the surrounding halo \cite{Birnboim2003,Veilleux2005,Dekel2009,Putman2012,Yu2026,Lyu2026a,Lyu2026b}.
The CGM is therefore the key interface where galaxies exchange baryons with their environment, and is essential for building a complete picture of galaxy evolution.

Neutral atomic hydrogen ($\hi$) directly traces the cold and warm phases of neutral gas in the ISM and CGM, and often extends far beyond the optical disk (e.g., \cite{Swaters2002,WangJ2013,Li2023}).
Absorption-line spectroscopy of bright background sources such as quasars is one of the most sensitive probes of the multiphase CGM, revealing a complex and extended multiphase medium containing a substantial fraction of galactic baryons \cite{Tumlinson2013,Werk2014,Werk2016,Chen2025,Kong2026}, but is limited by the availability and spatial distribution of background sources.
On the other hand, direct $\hi$ emission observations provide spatially resolved information on the morphology and kinematics of $\hi$ disks, as demonstrated by surveys such as The $\hi$ Nearby Galaxy Survey (THINGS; \cite{Walter2008}) and Local Irregulars That Trace Luminosity Extremes in The $\hi$ Nearby Galaxy Survey (LITTLE THINGS; \cite{Hunter2012}).

In recent years, several high-sensitivity interferometric programs have further built on detailed studies of $\hi$ disks and have attempted to map $\hi$ emission reaching into the CGM of nearby spiral galaxies, including Hydrogen Accretion in LOcal GAlaxies Survey (HALOGAS; \cite{Heald2011,Gentile2013,Marasco2019}), and MeerKAT $\hi$ Observations of Nearby Galactic Objects; Observing Southern Emitters (MHONGOOSE; \cite{Sorgho2019,Veronese2025,Marasco2025}).
Nevertheless, interferometric observations are known to miss spatially extended and low-column-density $\hi$ emission because of incomplete short-baseline coverage and limited sensitivity \cite{Walter2008,Thompson2017}.

Single-dish observations are therefore complementary, as they are more sensitive to faint $\hi$ emission and can recover the total $\hi$ flux over large spatial scales.
Green Bank Telescope (GBT) observations have revealed extra extended $\hi$ structures around nearby galaxies, although their $\rm 5\sigma$ sensitivities are typically limited to $N_{\hi} = 10^{18}\,{\rm cm}^{-2}$ over a 20 $\rm km\,s^{-1}$ channel (e.g., \cite{Pisano2014,Pingel2018}).
Recently, the FAST Extended Atlas of Selected Targets Survey (FEASTS; \cite{WangJ2023,WangJ2024}) and other deep observations (e.g., \cite{Xu2022,Yu2024}) with the Five-Hundred-meter Aperture Spherical radio Telescope (FAST; \cite{Nan2011,Li2018}) have revealed abundant diffuse and faint $\hi$ emission structures beyond the disks.
Wang et al.~\cite{WangJ2024} and Yang et al.~\cite{Yang2025} reached a $\rm 3\sigma$ (20 $\rm km\,s^{-1}$) column density depth of $N_{\rm HI} = 5\times 10^{17}\,{\rm cm}^{-2}$ and statistically quantified the diffuse and low-column-density $\hi$ component missed by interferometric observations.
A complementary strategy is to integrate much longer toward selected sightlines rather than mapping entire galaxies.
Reaching an unprecedented $\rm 5\sigma$ column-density sensitivity of $\rm < 10^{17}\,cm^{-2}$ over 20 $\rm km\,s^{-1}$ with GBT, Das et al.~\cite{Das2020,Das2024} and Rickel et al.~\cite{Rickel2026} reported detections of low-column-density $\hi$ in the CGM along the major and minor axes of NGC 891 and NGC 4565, although the detections may be affected by large beam sidelobes of GBT \cite{Yang2025}.

In this work, we used deep FAST ON--OFF observations of selected pointings around the nearby galaxy NGC 3198 as a pilot study to investigate the spatial distribution and kinematics of low-column-density $\hi$ emission across the outer disk--CGM interface.
NGC 3198 has been extensively studied because early observations of its extended $\hi$ disk were reported to exhibit a sharp radial break \cite{Maloney1993,Corbelli1993,Dove1994}.
However, recent analyses of deeper observations with HALOGAS \cite{Ianjamasimanana2018} and MHONGOOSE \cite{Veronese2026} do not detect a clear break, leaving both the existence of a sharp $\hi$ edge and its possible origin in photoionization by the ultraviolet background under debate.
FAST combines high sensitivity and efficient sampling with its 19-beam receiver, while its smaller beam ($\sim2\farcm 9$ compared with $\sim9\farcm 1$ for the GBT) reduces contamination from the bright $\hi$ disk.
Reaching an $\hi$ column-density sensitivity of $\sim10^{17}$ cm$^{-2}$ allows us to probe the regime where neutral gas begins to lose the protection through self-shielding against ionizing radiation.
This high sensitivity enables direct emission measurements of diffuse, low-column-density $\hi$ gas extending toward the self-shielding boundary, providing a unique opportunity to investigate its properties and explore the connection and transition between extended $\hi$ disks and the predominantly ionized CGM.

This paper is organized as follows. Section \ref{sec:Observations} describes the FAST observations and HALOGAS reference data.
Section \ref{sec:Method} presents the source-detection and the disk-subtraction procedures. 
Section \ref{sec:Results} presents the FAST spectra and the spatial, radial, and kinematic properties of the residual $\hi$ component. 
Section \ref{sec:discussion} discusses its possible physical origins and comparison with absorption-line CGM measurements.
Our main conclusions are summarized in Section \ref{sec:conclusions}.

\section{Observations and data reduction}
\label{sec:Observations}

\begin{figure*}[!t]
	\centering
	\includegraphics[width=0.85\linewidth]{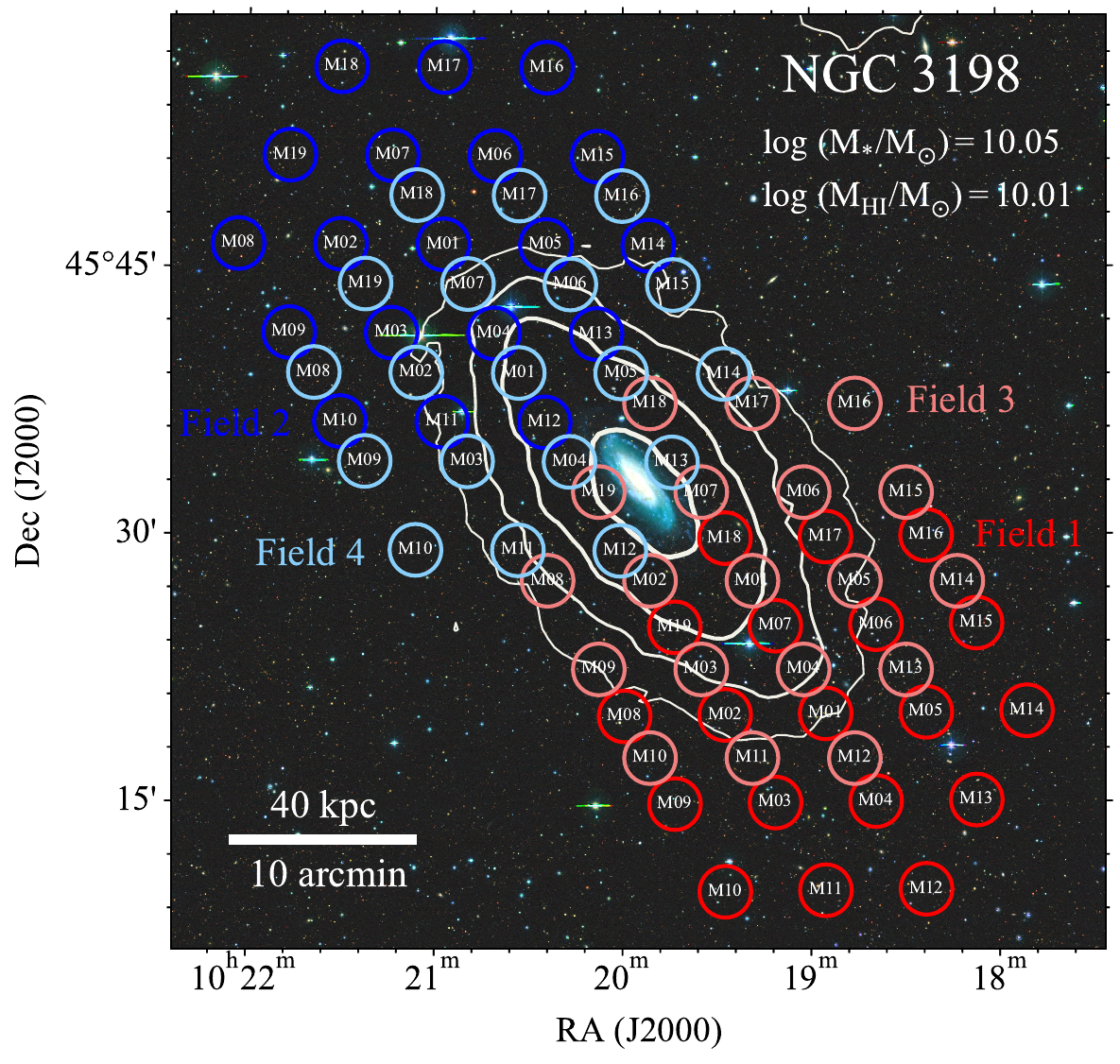}
	\caption{Schematic diagram of the FAST observations of NGC 3198. The background optical image is from the DESI Legacy Surveys, and the circles show the individual pointings of the FAST 19-beam receiver. The observations were divided into four fields. Fields 1 and 2 sample the slightly outer regions on the two sides of the galaxy and are shown in red and blue, respectively. Fields 3 and 4 are located closer to the inner part of the galaxy and are shown in light red and light blue. The white contours show the FEASTS $\hi$ column-density distribution at $\rm N_{\rm HI} = 10^{18},\,10^{19},\,10^{20},\,and\,10^{21}\,cm^{-2}$. The size of each circle corresponds to the average full width at half maximum (FWHM) of a single FAST beam, $\sim2\farcm 9$. }
	\label{fig:Figure1.pdf}
\end{figure*}

\subsection{FAST observations and data reduction}

We observed deep $\hi$ spectra of NGC 3198 with FAST on 2024 September 4 and 2025 January 12 and 14, using the L-band 19-beam receiver in ON--OFF mode (proposal ID: PT2024\_0075, PI: Fujia Li).
The observations were designed to search for low-column-density $\hi$ emission around the extended $\hi$ disk and disk--CGM interface.
The L-band 19-beam receiver of FAST covers a frequency range of 1.05--1.45 GHz with four polarization modes, and the FWHM of each raw beam is $\sim$2\farcm 82--2\farcm 95 at 1.42 GHz \cite{Jiang2020}.
We observed four fields around NGC 3198, with the individual pointings overlaid on the DESI optical Legacy Surveys\footnote{\url{https://www.legacysurvey.org/}. Image credit: Legacy Surveys / D. Lang (Perimeter Institute).} in Figure \ref{fig:Figure1.pdf}.
Two of these fields were placed farther out on the receding and approaching sides, respectively, while the other two were positioned slightly closer to the disk to fill the gaps between adjacent beams.
The white contours show the FEASTS $\hi$ column-density distribution, which extends significantly beyond the optical disk, while our pointing observations reach even farther into the outskirts of NGC 3198. 
Each field was observed with 12 ON--OFF cycles.
Each cycle consisted of 5 minutes on-source and 5 minutes off-source \footnote{The actual observing time also included an additional $\sim$2 minutes per cycle for switching between the ON and OFF positions}.
The total observing time per field was about 2.4 hours, corresponding to 1 hour of on-source integration for each pointing. 
The OFF positions were set to be located nearly one degree away from the ON positions and free of known $\hi$ sources or nearby galaxies within the relevant FAST beam and velocity range.
This minimized the possibility that real emission was subtracted through the OFF-source spectra.
The FAST data reduction and calibration were carried out with the $\hi$FAST pipeline\footnote{\url{https://hifast.readthedocs.io/en/v1.3/}} developed by Jing et al.~\cite{Jing2024}.
We first performed the frequency-dependent noise-diode calibration and baseline fitting, and then removed standing waves using the FFT filtering method \cite{Xu2025}.
After careful radio frequency interference (RFI) flagging, we separated the source (ON) and reference (OFF) observations, subtracted the OFF-source spectra from the ON-source spectra, and combined the individual cycles into one spectrum for each beam.
After frame conversion and velocity correction, the spectra were first Hanning-smoothed from the original velocity resolution of 1.6 to 3.2 km s$^{-1}$ to suppress high-frequency noise and spectral ringing, followed by Gaussian smoothing to a final velocity resolution of 7.5 km s$^{-1}$.
This procedure produced 76 final FAST spectra from the four fields.
The final FAST spectra have an average rms level of 0.12 mJy beam$^{-1}$, corresponding to a 3$\sigma$ $\hi$ column density of $\rm 1.6\times10^{17}\,cm^{-2}$ assuming a line width of 20 $\rm km\,s^{-1}$.
This sensitivity is comparable to or even better than that achieved in some of the deepest FAST $\hi$ emission observations (e.g., Xu et al. \cite{Xu2022}).
Table \ref{tab:obs_summary} presents some basic properties of NGC 3198 and the summary of our FAST observations.

\begin{table}[H]
\footnotesize
\centering
\caption{Galaxy NGC 3198 and our FAST observations.}
\label{tab:obs_summary}
\setlength{\tabcolsep}{3pt}
\begin{tabularx}{\linewidth}{@{}l>{\centering\arraybackslash}Xc@{}}
\hline\hline
Quantity & Value  & Reference \\
\hline
Target & NGC 3198 & \\
Hubble type & Sc & \\
Adopted distance & 13.8 Mpc & 1  \\
$\log (M_{*}/{\rm M}_{\odot})$ & 10.05 &  2\\
$\log (M_{HI}/{\rm M}_{\odot})$ & 10.01 &  2\\
Inclination & 72$^{\circ}$ &  3\\
$\hi$ radius$^{a}$ ($R_{\rm HI}$) & 8.02 arcmin & 2 \\
Optical radius ($R_{25}$) & 3.20 arcmin & 3 \\
Virial radius ($R_{\rm vir}$) & 235 kpc & 4\\
Systemic velocity & $\rm 657\,km\,s^{-1}$ & 5\\
\hline
Beam FWHM & 2.82--2.95 arcmin & 6 \\
Number of fields & 4 & This work\\
Number of sightlines & 76 & This work\\
On-source time & 60 minutes per sightline & This work\\
Spectral resolution & $\rm 7.5\,km\,s^{-1}$ & This work\\
Mean rms & 0.12 mJy beam$^{-1}$ & This work\\
3$\sigma$ N$_{\hi}$ sensitivity & $\rm 1.6\times10^{17}\,cm^{-2}$ & This work\\
\hline
\end{tabularx}
\par\smallskip{\footnotesize\raggedright
\textsuperscript{a}\,The $\hi$ radius, $R_{\rm HI}$, is defined as the radius measured at an $\hi$ surface density of $\rm 1\,{\rm M}_{\odot}\,{\rm pc}^{-2}$.
\newline
References: (1) Freedman et al.~\cite{Freedman2001}; (2) Wang et al.~\cite{WangJ2024}; (3) Walter et al.~\cite{Walter2008}; (4) Karukes et al.~\cite{Karukes2015}; (5) Gentile et al.~\cite{Gentile2013}; (6) Jiang et al.~\cite{Jiang2020}\par}
\end{table}

To test the observational performance of FAST, we also measured how the rms noise of the integrated spectra evolves with the accumulated integration time over the 12 cycles for the four fields. 
The results are presented in \ref{appendix:noise} and Figure \ref{fig:FigureA1.pdf}. 
In brief, the rms decreases with accumulated integration time, but the rms trends in Fields 2 and 3 are slightly flatter than the expected $t^{-1/2}$ trend.
Under good observing conditions, the rms of Field 4 decreases steadily and approximately as expected with accumulated integration time, indicating that the one hour on-source spectra are not dominated by a fixed systematic noise floor of FAST.

\subsection{Interferometric reference data}
Interferometric observations can miss diffuse, extended $\hi$ emission because of missing short spacings and limited surface-brightness sensitivity, but they provide a spatially resolved reference for the high-surface-brightness $\hi$ disk emission.
We used interferometric $\hi$ data from HALOGAS as a reference for the disk-dominated emission\footnote{\url{https://zenodo.org/records/2552349\#.XY3jnOczZ0s}}.
The HALOGAS survey provides $\hi$ observations at two different spatial resolutions, high-resolution ($\sim15^{\prime\prime}$) and low-resolution ($\sim30^{\prime\prime}$) data products. 
We adopted the low-resolution data cube, with a synthesized beam FWHM of 35\farcs 2$\times$33\farcs 5, which provides higher column-density sensitivity and thus maximizes the recovery of the disk emission.

Using the deep HALOGAS observations, Gentile et al.~\cite{Gentile2013} detected an extraplanar $\hi$ component in NGC 3198 in addition to the rotating thin disk, which accounts for about 15\% of the total $\hi$ mass. 
Similar extraplanar $\hi$ components have also been systematically studied in the broader HALOGAS survey \cite{Marasco2019}.
These results highlight the widespread presence of extraplanar $\hi$ gas in galaxies, which also motivates our search for further low-column-density $\hi$ emission with FAST.
In this work, we used the masked HALOGAS cube, convolved with the individual FAST beam responses, as a reference for the bright $\hi$ disk emission recovered by the interferometer, and focused on additional $\hi$ flux detected by FAST.
The residual emission is defined as the FAST measurement minus this beam-convolved HALOGAS reference, with the detailed method described in Section \ref{subsec:subtraction}.
The residual therefore traces $\hi$ emission that is not fully recovered by the interferometric observations, including diffuse extended structures and low-column-density emission.

\section{Method}\label{sec:Method}
\subsection{Source detection and RFI mask}
We searched for $\hi$ emission features in the one-dimensional FAST spectra after the final Hanning and Gaussian smoothing. 
Candidate source channels were first identified in the total FAST spectrum rather than in the residual spectrum. 
For each spectrum, we performed a Gaussian decomposition to identify both relatively narrow and broader spectral components using GaussPy+ \cite{Riener2019}.  
We adopted a minimum signal-to-noise ratio of ${\rm S/N}=2.5$ and a significance threshold of 2 to detect potential Gaussian $\hi$ emission. 
We also required each accepted component to have a minimum full width at half maximum of eight original spectral channels ($\sim$13 km $\rm s^{-1}$). 
All fitted components were visually inspected by comparing the Gaussian model with the original FAST spectrum. 
For spectra where the decomposition did not provide a good fit, a subset of the fitting parameters was manually adjusted to get a better result.
The resulting Gaussian components were used to define the source mask.
The expected rotational velocity range at each pointing was used as a broad diagnostic for identifying candidate emission, while isolated narrow features were visually inspected and masked as possible RFI.
The same source velocity window was then applied to the total FAST spectrum, the beam-convolved HALOGAS reference spectrum, and the residual spectrum. 
For sightlines without significant emission, we computed 3$\sigma$ column-density upper limits by adopting a velocity width of 20 $\rm km\,s^{-1}$.

\subsection{Definition of the residual $\hi$ component}\label{subsec:subtraction}
One of the main goals of this work is to investigate the low-column-density $\hi$ emission revealed by FAST that is not fully recovered by interferometric observations. 
The FAST spectra measure the total $\hi$ emission within each FAST beam, including the bright rotating disk and any additional components.
We therefore subtracted the disk reference from beam-convolved HALOGAS data cube from the FAST spectra and defined the remaining excess as the residual $\hi$ component.
We also compared the residuals obtained using a $^{\rm 3D}$Barolo disk model and found generally consistent results, with some differences in the outer regions likely due to asymmetries and warps in the $\hi$ disk.
We therefore adopted the observed HALOGAS cube as the disk reference to minimize the potential effects of these structures.
The final residual $\hi$ component contains large-scale diffuse and/or low-column-density $\hi$ emission, which could be associated with the outer disk, extraplanar regions, and the disk--CGM interface. 

FAST has a smaller and better-characterized beam response than the GBT, with its response decreasing to approximately $10^{-3}$ of its peak value at an offset of 8$^{\prime}$ from the beam center \cite{WangJ2023}.
We have made some efforts to account for various factors to minimize the potential effects from the beam responses.
Specifically, we accounted for the effects of the individual FAST beam shapes and possible FAST pointing uncertainties before performing the disk subtraction.
For the beam shape side, since FAST has a relatively large beam size, the HALOGAS cube must first be convolved with the FAST beam to predict how the disk emission would appear in the FAST observations. 
This step is particularly important in the outer regions, where it allows us to quantify the contribution from disk emission leaking into the outer sightlines through the FAST beam response.
After source finding and masking with the Source Finding Application (SoFiA-2; \cite{Serra2015,Westmeier2021}), we convolved the masked HALOGAS data cube separately with the full beam patterns of each of the 19 FAST beams. 
Rather than assuming a common Gaussian beam, these individual beam responses account for the differences in the main-beam and sidelobe responses among the 19 beams, while differences in beam gains were also taken into account during flux density calibration \cite{Jiang2020,Jing2024}. 
This procedure produced 19 different beam-convolved HALOGAS cubes, each corresponding to one of the 19 FAST beams.
Furthermore, we also accounted for the small positional jitter in the FAST observations.
From the recorded telescope positions, the typical pointing scatter was measured to be 5\farcs 7, 5\farcs 6, 5\farcs 9, and 7\farcs 5 for Fields 1--4, respectively.
For each FAST spectrum sampled at 0.5 s intervals, we used its recorded RA-Dec position to extract the corresponding spectrum from the beam-convolved HALOGAS cube. 
The extracted HALOGAS spectra were then averaged over all recorded FAST sampling positions for each beam in a given field, producing disk references matched to the actual FAST observations.
This procedure allows us to model how the $\hi$ disk reference traced by HALOGAS would be observed by FAST, while taking into account both the FAST beam responses and the actual RA-Dec sampling uncertainties of the observations.
The final residual $\hi$ flux was obtained by subtracting the corrected HALOGAS-traced disk reference from the direct FAST measurement in each beam.
We also adopted an absolute flux calibration uncertainty of 5\% for the FAST measurements (e.g., \cite{Jing2024,WangJ2026}) and assumed a similar 5\% for HALOGAS data.
These calibration uncertainties, together with the FAST measurement uncertainties, were propagated into the uncertainty of the residual $\hi$ flux.

\section{Results}\label{sec:Results}
\subsection{FAST spectra and residual emission}\label{subsec:2d}

\begin{figure*}[htb]
	\centering
	\includegraphics[width=0.9\linewidth]{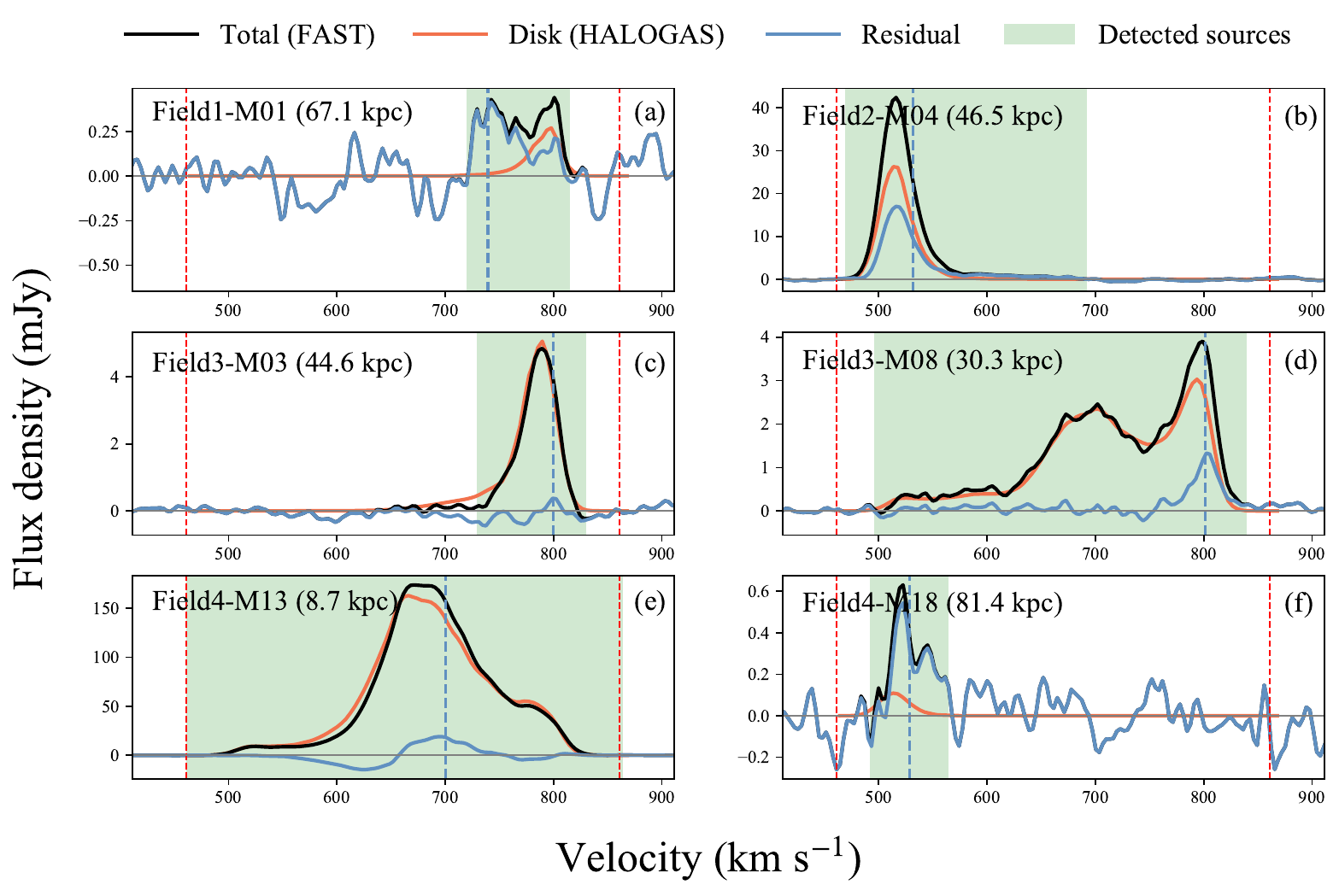}
	\caption{Representative spectra spanning disk-dominated, mixed, and residual-dominated sightlines. Black, orange, and blue curves show the total FAST spectra, the disk reference spectra from beam-convolved HALOGAS, and their residual spectra. Panels (a)–(f) correspond to six selected FAST pointings from the four fields. Red and blue vertical dashed lines indicate the velocity range of the whole rotating disk of NGC 3198 and flux-weighted line-of-sight velocities of residual components, respectively, and green shaded regions mark the velocity windows of detected $\hi$ emission features. The projected distance from the galaxy center is shown in parentheses in each panel. The spectra for all four fields are presented in \ref{appendix:spectra}.}
	\label{fig:Figure2.pdf}
\end{figure*}

\begin{figure*}[!t]
	\centering
	\includegraphics[width=0.85\linewidth]{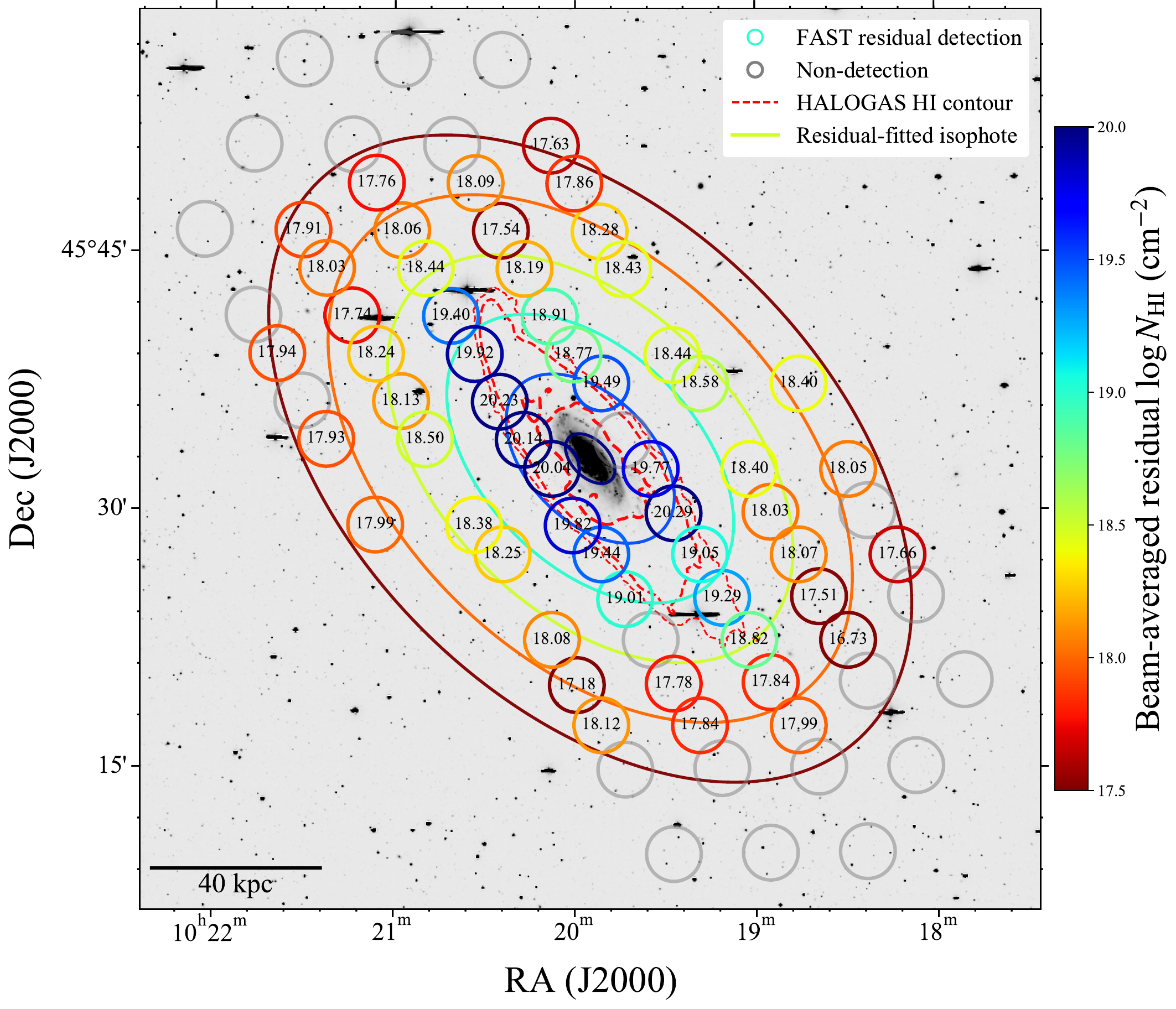}
	\caption{Spatial distribution of the beam-averaged residual $\hi$ column density around NGC 3198. The background shows the DESI $g$-band optical image and red dashed contours show the HALOGAS $\hi$ column-density distribution at $\rm N_{\rm HI} = 10^{19},\,10^{20},\,and\,10^{21}\,cm^{-2}$. Colored circles show FAST residual detections, with the measured $\rm \log N_{\rm HI}$ values labeled at each pointing, while grey circles mark non-detections. Colored ellipses show isophotes of a fixed-center elliptical radial model fitted to the residual detections at $\rm N_{\rm HI} = 10^{17.5},\,10^{18},\,10^{18.5},\,10^{19},\,10^{19.5},\,and\,10^{20}\,cm^{-2}$. The ellipses provide only a visualization of the average spatial trend, because the FAST pointings do not Nyquist-sample the full field.}
	\label{fig:Figure3.pdf}
\end{figure*}

We first compare the FAST spectra and the corresponding HALOGAS disk references to identify the additional $\hi$ emission.
We detected $\hi$ emission in the total FAST spectra of 56 of the 76 sightlines, with six representative spectra shown in Figure \ref{fig:Figure2.pdf} to show the range of observed spectral behavior.
The total FAST spectra, the disk reference spectra from HALOGAS, and their residual spectra are shown in black, orange, and blue curves, respectively.
The red vertical dashed lines indicate the velocity range of the galaxy rotation and the green shaded regions mark the detected velocity windows.
The residual $\hi$ shows rich and diverse properties, and the spectra presented here are selected as representative examples.
Panel (a) shows the central beam of Field 1, which lies approximately along the galaxy major axis and whose FAST spectrum exhibits a low-velocity excess in addition to the disk component.
Panel (b) shows the M04 beam in Field 2, where the disk component is significantly lower than the total FAST emission, leaving a clear residual $\hi$ flux. 
In contrast, the M03 beam in Field 3 shown in Panel (c) has a total FAST flux that is almost entirely consistent with the disk component.
Panel (d) presents the M08 beam in Field 3, where the total FAST emission is largely consistent with the disk component except for a residual feature at the high-velocity end.
The M13 beam in Field 4, shown in Panel (e), provides a representative inner-disk reference case.
The total FAST spectrum broadly agrees with the disk reference, although small residual features remain, which may arise from imperfect beam matching between FAST and HALOGAS or from differences in spatial sampling between the two observations.
Finally, the M18 beam in Field 4 shown in Panel (f) shows an outer region of the galaxy where the $\hi$ emission is strongly dominated by the residual component.

The spectra of all four fields are presented in \ref{appendix:spectra} (Figures \ref{fig:FigureB1.pdf}--\ref{fig:FigureB4.pdf}).
The relatively inner Fields 3 and 4 detect $\hi$ emission in nearly all FAST beams, mostly dominated by the bright interferometer-recovered disk component. 
The relatively outer Fields 1 and 2 show fewer significant $\hi$ detections but include more sightlines where the disk reference is weak.
In these regions, especially in the outermost parts of the galaxy, the residual measurements therefore provide nearly direct FAST constraints on low-column-density $\hi$ emission.
Overall, these spectra show that the bright HALOGAS $\hi$ disk reference dominates the inner pointings, while the residual component becomes increasingly important in the outer sightlines.
These results suggest that low-column-density $\hi$ may be widespread around the outer $\hi$ disk of NGC 3198.

Figure \ref{fig:Figure3.pdf} shows the spatial distribution of the beam-averaged residual $\hi$ column densities measured from 76 FAST pointings, overlaid on the DESI $g$-band optical image.
The strongest residual components, with $\log N_{\rm HI}\sim 20$, are concentrated near the $\hi$ disk traced by HALOGAS, whereas lower-column-density detections are distributed over a larger projected area.
Several residual detections with $\log N_{\rm HI}\lesssim 18.2$ are located in the outer regions of the galaxy, significantly beyond the HALOGAS $\hi$ contours.
This indicates that the FAST excess is not restricted to regions dominated by bright $\hi$ disk emission and cannot be explained solely by the FAST beam response from the disk emission.
The non-detection near the galaxy center may be attributed to the spatial inhomogeneity of the residual $\hi$ component or the dominance of bright disk emission, which is largely recovered by HALOGAS, leaving no significant excess emission after subtraction.

To summarize the large-scale spatial trend, we fitted an elliptical radial model to the residual $\hi$ detections.
The model assumes that the residual column density decreases linearly in logarithmic space with elliptical radius.
The center was fixed to the adopted center of NGC 3198, while the position angle (PA), axis ratio ($q=b/a$), central residual $\hi$ column density, and radial scale were allowed to vary.
The parameters were determined using a least-squares fit to the detected residual components.
The resulting isophotes are shown in Figure \ref{fig:Figure3.pdf} with colored ellipses and provide an approximate representation of the global geometry ($\rm PA=45^{\circ}$ and $q=0.62$) and radial decline of the detected residual $\hi$ emission.
The PA is similar to that of the HALOGAS $\hi$ disk, whereas the axis ratio is larger than that of the HALOGAS $\hi$ disk of NGC 3198 ($\rm PA=33^{\circ}$ and $q=0.35$).
It is worth noting that because the FAST pointings are sparse and do not Nyquist-sample the full field, these ellipses should be interpreted only as an axisymmetric representation of the average spatial distribution rather than as a direct measurement of the intrinsic $\hi$ geometry.

\subsection{Radial $\hi$ gas column-density profile}

\begin{figure*}[!tp]
	\centering
	\includegraphics[width=1\linewidth]{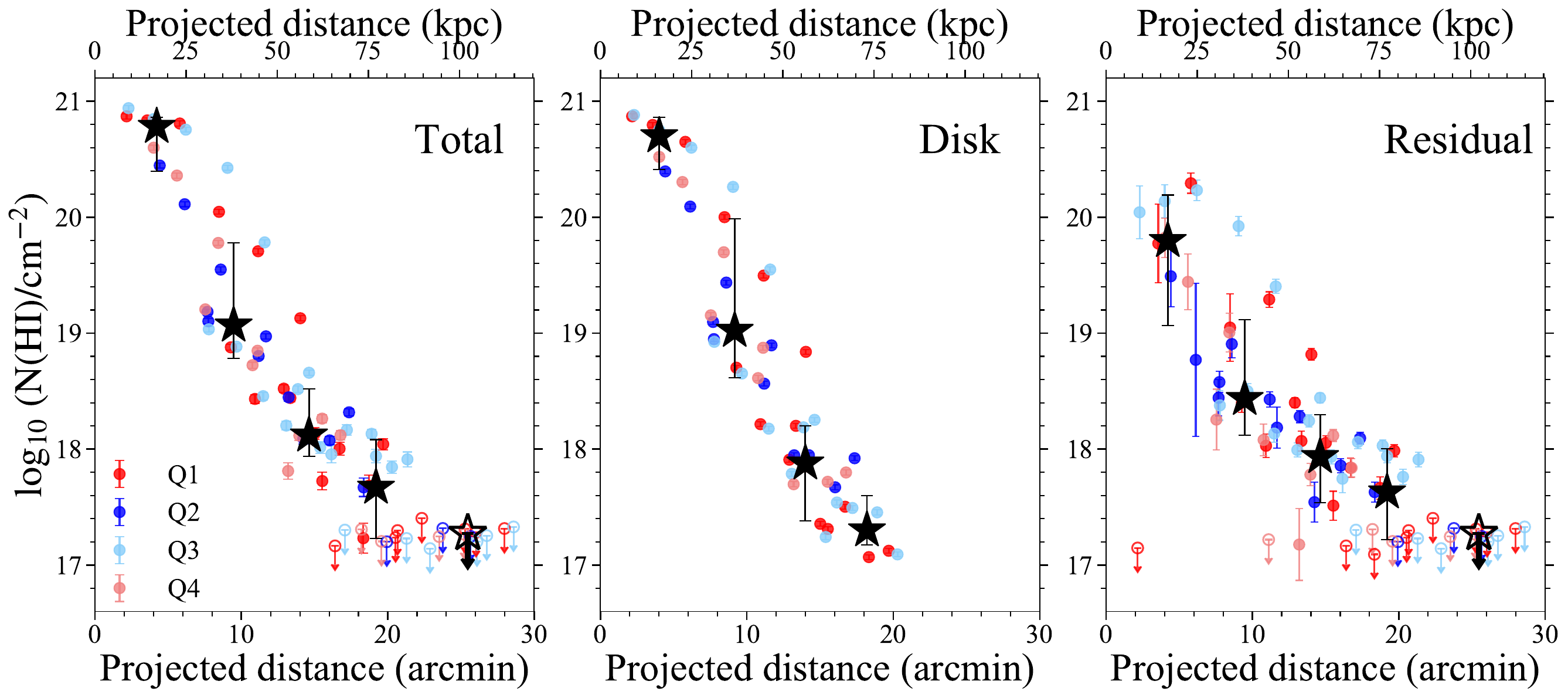}
	\caption{Radial profiles of the beam-averaged $\hi$ column density around NGC 3198. The left, middle, and right panels show the total FAST emission, the disk reference from the beam-convolved HALOGAS, and the residual emission, respectively. Different colors denote the four spatial quadrants defined by the major and minor axes, numbered counterclockwise starting from Q1 on the western side above the major axis in the receding half of the galaxy. Filled points indicate detections, while open points with arrows indicate 3$\sigma$ upper limits. Black stars indicate the median values in radial bins.}
	\label{fig:Figure4.pdf}
\end{figure*}

Figure \ref{fig:Figure4.pdf} shows the beam-averaged $\hi$ column densities as a function of projected distance from NGC 3198.
The three panels show, from left to right, the total $\hi$ emission measured by FAST spectra, the disk reference emission measured from the beam-convolved HALOGAS data, and the residual $\hi$ component after subtracting the disk reference emission from the total $\hi$ emission.
Filled points show detections and open points with downward arrows indicate 3$\sigma$ column-density upper limits.
The four fields are divided by the major and minor axes into four spatial quadrants, shown in different colors and numbered counterclockwise from Q1, which lies on the western side above the major axis in the receding half of the galaxy.
Overall, the receding and approaching sides show no significant systematic difference.

The total FAST profile declines with projected distance, decreasing from $N_{\rm HI}\sim 10^{21}\,{\rm cm^{-2}}$ in the inner regions to $N_{\rm HI}\lesssim 10^{17.2}\,{\rm cm^{-2}}$ in the outer region at $\gtrsim 22$ arcmin. 
Within the sampled radial range, we find no obvious sharp break in the total $\hi$ column density profile.
A particularly rapid decline occurs between $N_{\rm HI}\sim10^{20}$ and $10^{19}$ cm$^{-2}$, followed by a more gradual decrease at lower column densities.
The HALOGAS-based disk reference shows a rapid radial decrease throughout the disk, indicating that the bright $\hi$ disk dominates the total FAST emission in the inner region, while declining to $N_{\rm HI}\lesssim 10^{17.2}\,{\rm cm^{-2}}$ at $\gtrsim 18$ arcmin. 

After subtracting the disk-reference contribution, residual $\hi$ emission is detected over a broad range of projected distances.
Although this component is generally fainter than the disk emission, it remains detectable beyond the $\hi$ disk and can be traced out to $\sim 22^{\prime}$, corresponding to $\sim 85\,{\rm kpc}$ at the adopted distance of NGC 3198. 
At small projected distances, the residual component also decreases rapidly but exhibits larger scatter, reflecting the inhomogeneous distribution of low-column-density gas.
The residual profile declines more gradually than the disk reference beyond $N_{\rm HI}\sim10^{18.5}$ cm$^{-2}$, and many residual detections reach low column densities of $N_{\rm HI}\lesssim10^{18.0}$ cm$^{-2}$, suggesting a continuous extension of low-column-density $\hi$ gas into the disk--CGM interface.
To test whether the extended residual $\hi$ emission could be contaminated by beam sidelobe responses to high-column-density diffuse $\hi$ emission missed by the interferometric observations from the inner regions, we performed a test using two assumed diffuse $\hi$ distribution models and compared their beam-convolved profiles with the observed residual $\hi$ (see \ref{appendix:sidelobe} and Figure \ref{fig:FigureC1.pdf}).
The resulting convolved profiles generally fall below the observed residual $\hi$ column densities at large projected distances, suggesting that beam responses alone cannot account for the extended outer residual detections.
Integrating the fitted elliptical residual profile from Section \ref{subsec:2d} out to $R\sim22^{\prime}$ gives an approximate residual $\hi$ mass of $\sim1.0\times 10^{9}\,{\rm M}_{\odot}$, corresponding to $\sim10\%$ of the total $\hi$ mass of NGC 3198 ($M_{\rm HI}=10^{10.01}{\rm M}_{\odot}$).
The outer residual $\hi$ beyond $R_{\rm HI}$ contributes $\sim 3.6\times10^{8}\,{\rm M}_{\odot}$, accounting for about 36\% of the total residual $\hi$ mass and $\sim 3.5\%$ of the total $\hi$ mass of NGC 3198.
This result suggests that the low-column-density $\hi$ gas does not terminate sharply at the edge of the bright $\hi$ disk. 
Instead, the FAST data reveal beam-averaged residual $\hi$ extending beyond the $\hi$ disk, consistent with a gradual transition between the outer $\hi$ disk and the disk--CGM interface.

\begin{figure}[H]
	\centering
	\includegraphics[width=1\linewidth]{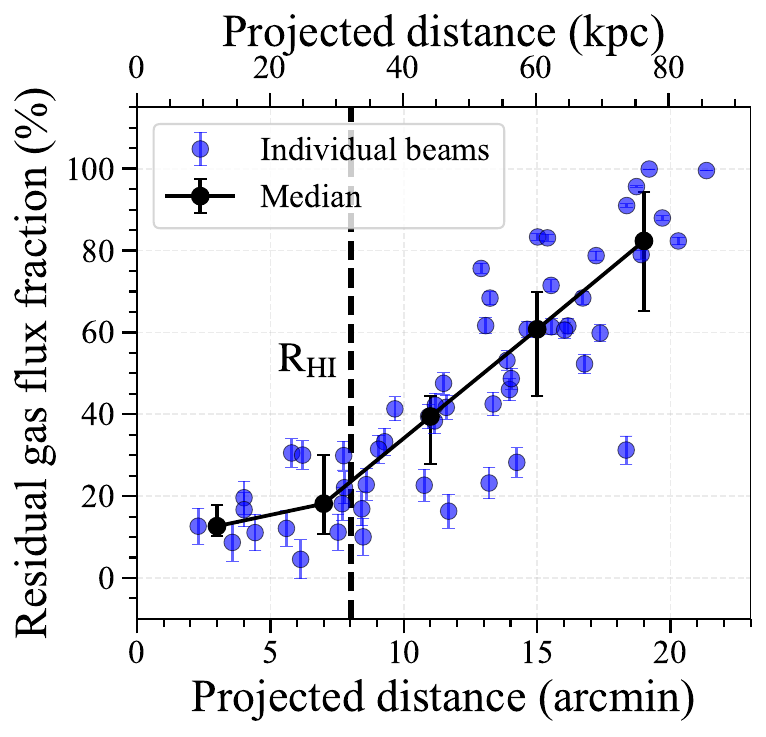}
	\caption{Radial variation of the residual $\hi$ flux fraction, defined as the residual $\hi$ flux divided by the total FAST emission flux within the source velocity window. Individual FAST beams are shown as blue circles, and black circles indicate the median values in each bin. The vertical dashed line marks the characteristic $\hi$ radius, $R_{\rm HI}$. The error bars include both the measurement uncertainties of the FAST spectra and absolute flux calibration uncertainties of 5\% for the FAST and HALOGAS measurements.}
	\label{fig:Figure5.pdf}
\end{figure}

\subsection{Residual flux fraction}
We calculated the relative contributions of the residual $\hi$ components to the total FAST $\hi$ flux within the source velocity window for each sightline as a function of projected distance, as shown in Figure \ref{fig:Figure5.pdf}.
The error bars include both the measurement uncertainties of the FAST spectra and absolute flux calibration uncertainties of 5\% for the FAST and HALOGAS measurements.
The uncertainties in the residual flux fraction are calculated by propagating the uncertainties in the FAST and HALOGAS measurements as follows:
\begin{equation}
\sigma_{f_{\rm residual}}^2 =
\left(\frac{F_{\rm HALOGAS}}{F_{\rm Total}^2}\right)^2
\sigma_{F_{\rm Total}}^2
+
\left(\frac{1}{F_{\rm Total}}\right)^2
\sigma_{F_{\rm HALOGAS}}^2.
\end{equation}
The resulting uncertainties in the residual flux fraction are smaller at larger projected distance primarily because the disk-to-total flux ratio decreases with radius, reducing the contribution from flux calibration uncertainties.
Even under a conservative scenario in which the FAST flux is reduced by 5\% and the HALOGAS flux is increased by 5\%, the residual $\hi$ emission remains dominant in the outer regions, with the flux fraction decreasing slightly from 80\% to 78\%.
Within the characteristic $\hi$ disk radius ($R_{\rm HI}=8$ arcmin) from Wang et al.~\cite{WangJ2024}, the disk reference typically accounts for most of the FAST flux.
The residual $\hi$ flux fractions are only $\sim$0--20\% within $R_{\rm HI}$, consistent with the expectation that the bright disk dominates the $\hi$ budget at small radii.
The residual $\hi$ flux fraction then increases systematically with projected distance, and the outer regions become dominated by the residual gas only beyond $\rm \gtrsim 2\,R_{\rm HI}$ ($\rm >4\,R_{25}$).
This trend suggests that the residual $\hi$ component becomes increasingly important relative to the bright disk toward larger projected distance, consistent with a gradual transition from the outer disk to the disk--CGM interface.

The residual flux fraction shows significant scatter at fixed projected distance.
This is expected because we do not deproject the projected distances to galactocentric radii.
The true geometry and inclination of the low-column-density $\hi$ gas are unknown and may not follow those of the $\hi$ disk. 
In addition, the relatively large FAST beam provides a beam-averaged measurement that samples many unresolved gas structures over a physical scale of approximately 10 kpc.
Variations in azimuthal position and the spatial distribution of the potential gas structures can consequently produce differences in the residual fraction even at similar projected distances.
Despite this scatter, the systematic increase in the residual fraction with radius remains significant, indicating that low-column-density $\hi$ contributes an increasingly large fraction of the total $\hi$ emission toward the outskirts of NGC 3198.

\subsection{Kinematics}
\begin{figure*}[!t]
	\centering
	\includegraphics[width=1\linewidth]{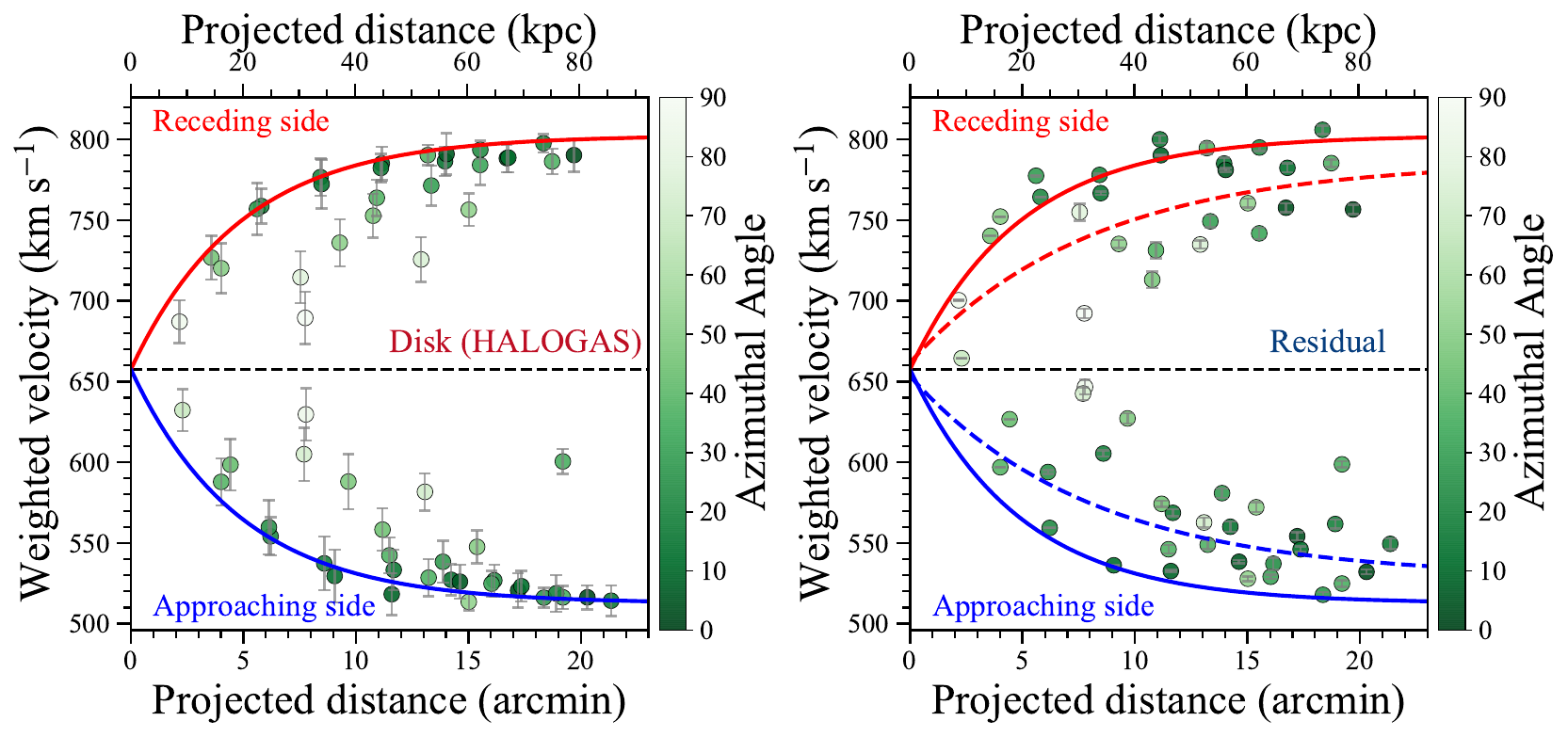}
	\caption{Flux-weighted velocities of the HALOGAS disk reference and the FAST residual component. The left panel shows the beam-matched HALOGAS reference velocities, and the right panel shows the residual velocities, both as functions of projected distance. Color scale indicates azimuthal angle and the dashed horizontal line marks the systemic velocity of NGC 3198. Solid curves show the fitted outer velocity envelopes, while dashed curves in the right panel indicate the corresponding 50\% velocity envelopes, defined as half of the fitted velocity offsets from the systemic velocity based on the HALOGAS disk reference.}
	\label{fig:Figure6.pdf}
\end{figure*}

\begin{figure*}[!t]
	\centering
	\includegraphics[width=1\linewidth]{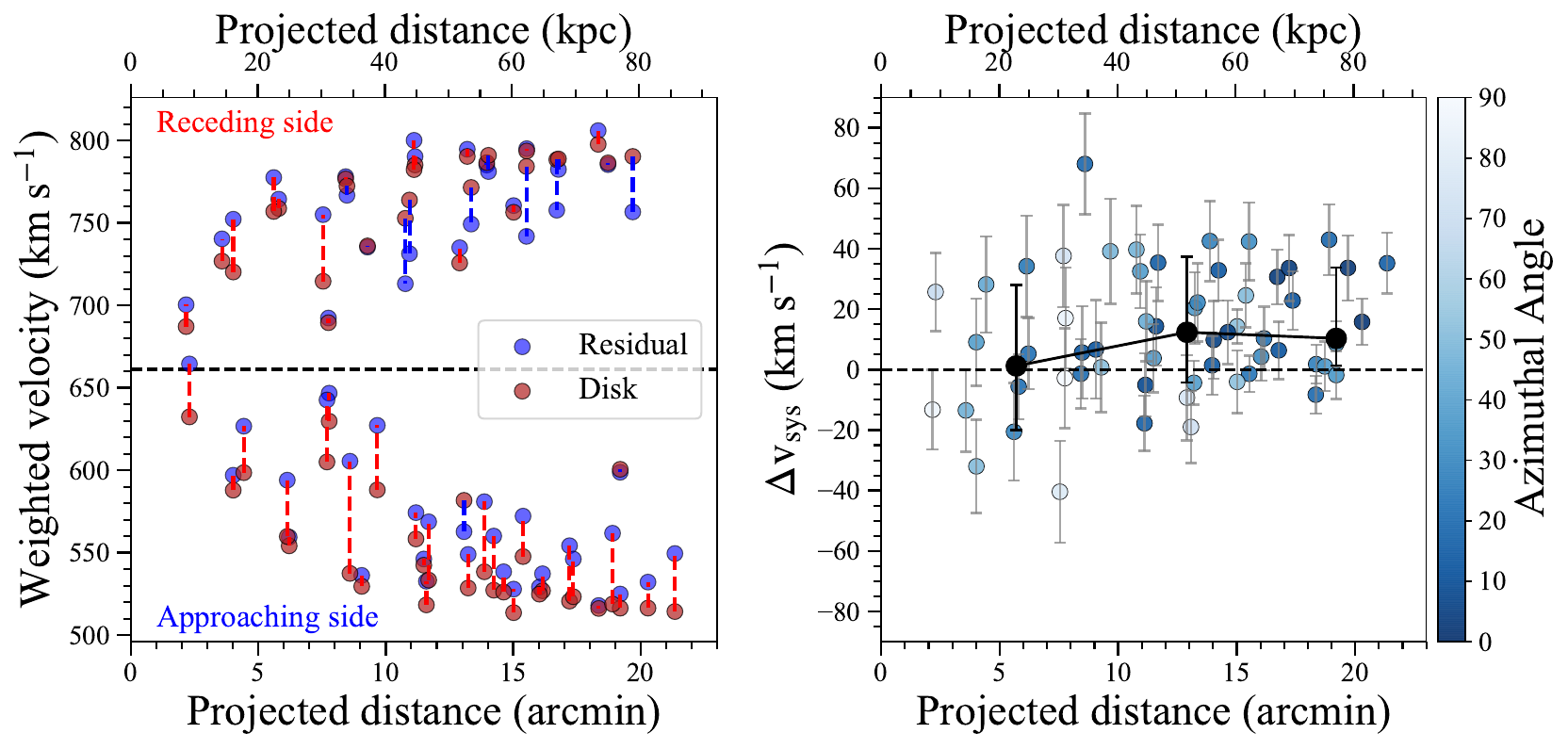}
	\caption{Velocity offsets between the HALOGAS disk reference and the FAST residual component. Left: paired disk reference and residual weighted velocities for the same sightlines, with dashed connectors showing the shift from the disk reference to the residual component. Right: velocity-offset difference, $\Delta v_{\rm sys}=-{\rm sign}(v_{\rm disk}-v_{\rm sys})\times(v_{\rm res}-v_{\rm disk})$, where positive values indicate residual gas closer to systemic velocity than the local disk reference. The color scale indicates azimuthal angle, and the black points with error bars show the median values in each bin.}
	\label{fig:Figure7.pdf}
\end{figure*}

Figure \ref{fig:Figure6.pdf} shows the flux-weighted line-of-sight velocities of the disk reference from the beam-convolved HALOGAS data cube (left panel) and the FAST residual $\hi$ component (right panel) as a function of projected distance.
The dashed horizontal line marks the systemic velocity of NGC 3198. 
Circles above and below the systemic velocity correspond to the receding and approaching sides of the galaxy, respectively, and the colorbar shows the azimuthal angle of each sightline with respect to the galaxy major axis.
The uncertainties of the flux-weighted velocities were estimated for the FAST and HALOGAS spectra using Monte Carlo simulations based on their respective spectral noise levels.
The standard deviations of the resulting velocity distributions were adopted as the 1$\sigma$ measurement uncertainties.
We used the following empirical function to describe the radial relation of the outer velocity envelope
\begin{equation}
\Delta v(R)=\Delta v_{\rm r}
\left[1-\exp\left(-\frac{R}{R_{\rm c}}\right)\right],
\end{equation}
where $\Delta v_{\rm r}$ is the asymptotic line-of-sight velocity offset at large projected distance, approximately tracing the projected rotation velocity, and $R_{\rm c}$ is the characteristic radial scale over which the velocity offset approaches this asymptotic value.

The disk reference broadly traces the expected rotating $\hi$ disk, with sightlines on the receding and approaching sides lying preferentially above and below the systemic velocity, respectively. 
The smaller velocity offsets from the systemic velocity in some sightlines can be naturally explained by their larger azimuthal angles from the major axis, which reduce the line-of-sight projection of disk rotation.
The disk outer envelope rises rapidly at small projected distances and approaches an approximately constant velocity at large projected distance, consistent with a flattened rotation curve.
The sightlines lying close to the envelope generally have small azimuthal angles relative to the major axis.

The residual $\hi$ gas also follows a broadly similar approaching/receding pattern to the disk reference, consistent with a kinematic association with the disk.
However, some detections show velocities that have larger scatter and deviate from regular rotation.
Although the residual sightlines with the largest velocity offsets nearly reach the outer velocity envelopes, several residual sightlines exhibit significantly smaller velocities despite their small azimuthal angles, with some lying even closer to the systemic velocity than the 50\% envelopes shown as dashed curves.
This suggests that, although the residual velocities retain a rotation-like pattern, their velocity distribution cannot be explained solely by azimuthal projection and the residual gas may not reside in a geometrically thin, regularly rotating disk.
To quantify how strongly the residual $\hi$ retains the rotation pattern, we defined $f_{50}$ as 
\begin{equation}
f_{\rm 50}=\frac{\left|v-v_{\rm sys}\right|}{\Delta v_{\rm 50}(R)\,|\cos\phi|},
\end{equation}
where $\Delta v_{50}({\rm R})$ is the 50\% velocity envelope, corresponding to half of the velocity offset from the systemic velocity at each projected radius based on the HALOGAS disk reference, and $\phi$ is the deprojected azimuthal angle measured from the major axis.
$f_{50}\geq1$ indicates that the residual $\hi$ exhibits a velocity offset larger than the 50\% velocity envelope after correcting for azimuthal projection, suggesting that it maintains a substantial rotational component.
Using this criterion, 65.5\% of the residual $\hi$ detections have $f_{50}\geq1$, compared with 98.3\% for the disk.
This comparison indicates a substantial departure of the residual velocity distribution from the disk reference, despite the persistence of an overall disk-like rotational pattern.

We then compared the velocity difference between the disk and residual $\hi$ gas by displaying the paired disk reference and residual $\hi$ gas velocities for the same sightlines in the left panel of Figure \ref{fig:Figure7.pdf}.
The red and blue points show the flux-weighted velocities of the disk reference and residual $\hi$ component, respectively, for each beam, with paired measurements connected by dashed lines. 
Red dashed lines indicate that the residual $\hi$ is shifted toward the receding-side velocity relative to the disk component, while blue dashed lines indicate shifts toward the approaching-side velocity.
At projected distances smaller than $\sim 10^{\prime}$ , the residual $\hi$ velocities appear to be systematically shifted toward the receding side relative to the disk reference. 
At larger projected radii, however, the residual $\hi$ velocities tend to move closer to the systemic velocity. 

We quantified the relative offset from the systemic velocity using $\Delta v_{\rm sys}=-{\rm sign}(v_{\rm disk}-v_{\rm sys})\times(v_{\rm res}-v_{\rm disk})$.
Positive values indicate that the residual $\hi$ gas is closer to the systemic velocity than the local disk reference.
The results are shown in the right panel of Figure \ref{fig:Figure7.pdf}.
Although the overall correlation between $\Delta v_{\rm sys}$ and projected distance is weak (Kendall's $\tau=0.16$, $p=0.08$), the residual $\hi$ at large projected distances still exhibits a positive $\Delta v_{\rm sys}$, indicating a small offset toward the systemic velocity relative to the disk reference.
This behavior is consistent with a lagging-rotation extraplanar $\hi$ component previously revealed in Gentile et al.~\cite{Gentile2013} and Marasco et al.~\cite{Marasco2019}.
At projected distances larger than 50 kpc, the median $\Delta v_{\rm sys}$ is 13.2$^{+14.4}_{-17.0}$ km s$^{-1}$, comparable to the rotational lag of 12.9 km s$^{-1}$ at $h=h_{z}=1.4$ kpc from the vertical rotational gradient of $-9.2\ {\rm km\,s^{-1}\,kpc^{-1}}$ inferred from the HALOGAS observations \cite{Marasco2019}.
These deep observations suggest that NGC 3198 may host a more extended and spatially widespread reservoir of lagging diffuse or low-column-density $\hi$ gas than previously identified from interferometric data, with some detected gas exhibiting kinematic deviations from regular rotation.

\section{Discussion}\label{sec:discussion}
\subsection{What Does the Residual Component Trace?}
The residual $\hi$ emission is defined as the FAST observation minus the beam-convolved HALOGAS datacube. 
It can therefore include several contributions. 
First, part of the residual may arise from instrumental or calibration effects, although these effects are thought not to dominate the signal. 
We have accounted for absolute flux calibration uncertainties of 5\% for the FAST and HALOGAS measurements.
Furthermore, we also accounted for the measured FAST scan trajectories and beam shape response before subtracting the disk reference.
These corrections greatly reduce the potential impact of instrumental and calibration effects.
The $\hi$ emission detected in the outer regions of NGC 3198 ($N_{\rm HI}\sim10^{18}\,{\rm cm}^{-2}$) is substantially stronger than the expected beam contamination from the disk edge ($N_{\rm HI}\sim10^{19}\,{\rm cm}^{-2}$), located approximately 6--10$^{\prime}$ away.
The FAST beam response decreases to approximately $\rm 10^{-3}$ of its peak value at an offset of $8^{\prime}$ (see Figure 18 in Wang et al.~\cite{WangJ2023}).
In particular, the residual component also exhibits several properties (see Figure \ref{fig:Figure2.pdf}) that are difficult to explain by a simple instrumental origin alone.

A physically more interesting contribution is real large-scale diffuse and/or low-column-density $\hi$ emission that is not fully recovered by the interferometric observations. 
This may arise from incomplete short-baseline coverage and limited surface-brightness sensitivity of the interferometric data (e.g., \cite{Das2020,WangJ2024}).
Some spectra shown in Figure \ref{fig:Figure2.pdf} and \ref{fig:FigureB1.pdf}--\ref{fig:FigureB4.pdf} indeed show multiple velocity components, suggesting that the residual emission may consist of several distinct components.
The low-column-density disk component may extend beyond the bright $\hi$ disk into the outer regions of the galaxy, retaining the information of disk rotation and warps.
The additional extraplanar $\hi$ component extends previous HALOGAS studies of NGC 3198, which found a lagging extraplanar thick $\hi$ component in addition to the thin rotating disk \cite{Gentile2013}, and broader HALOGAS results showing that extraplanar $\hi$ components are common in nearby disk galaxies \cite{Marasco2019}.
Our FAST observations may therefore detect a more extended and lower-column-density extraplanar $\hi$ component toward the disk--CGM transition. 
The residual gas extends to larger projected radii than previously detected extraplanar $\hi$ structures and some detections exhibit kinematic deviations from a regularly rotating disk.

\subsection{Possible physical origins}
The residual gas may have several physical origins.
One natural interpretation is that it represents a low-density extension of the extraplanar $\hi$ layer already detected in NGC 3198 \cite{Gentile2013}, potentially associated with galactic fountain recycling.
In galactic fountain models, stellar feedback expels cool gas out of the disk, where it can interact with the surrounding hot halo, lose angular momentum, and return at a lower rotational velocity \cite{Fraternali2008,Marinacci2011,Fraternali2017,Marasco2019}.
The slight shift of the residual centroids toward the systemic velocity is qualitatively consistent with such lagging extraplanar gas.
Moreover, the similarity between the residual and disk velocity patterns is consistent with at least part of the residual gas retaining disk-like angular momentum.

Another possible contribution to the residual emission is spatially distributed, low-column-density gas infalling toward the outer disk (e.g., \cite{Sancisi2008,Putman2012}).
Directly identifying gas accretion is observationally challenging because the infalling gas is expected to be multiphase, while neutral gas occupies only a fraction of the total inflow and can mix with recycled outflows from the disk (e.g., \cite{Joung2012,Fraternali2017}), and the associated neutral emission can have very low surface brightness \cite{Marinacci2010}.
The residual $\hi$ in NGC 3198 does not provide direct evidence for ongoing cosmological accretion, although we find that emission features in some adjacent outer beams appear to show coherent flux and velocity variations.
Whether these structures truly represent accreting $\hi$ gas requires further confirmation from future deep and spatially resolved $\hi$ mapping observations.

Environmental processes such as tidal interactions and ram-pressure stripping can produce low-column-density $\hi$ structures in galaxy outskirts, even when the optical disk remains relatively regular (e.g., \cite{Sancisi2008,Putman2012,WangJ2023}).
However, our FAST pointing observations do not reveal clear tidal features, and NGC 3198 has no massive companion and does not reside in a dense environment, making these processes less likely to dominate the widespread residual $\hi$ emission.

We therefore interpret the residual component as most likely tracing low-column-density, beam-averaged $\hi$ associated with the projected outer disk and the disk--CGM transition region of NGC 3198.

\subsection{Comparison with Absorption-line CGM Measurements and Models}

\begin{figure}[H]
	\centering
	\includegraphics[width=1\linewidth]{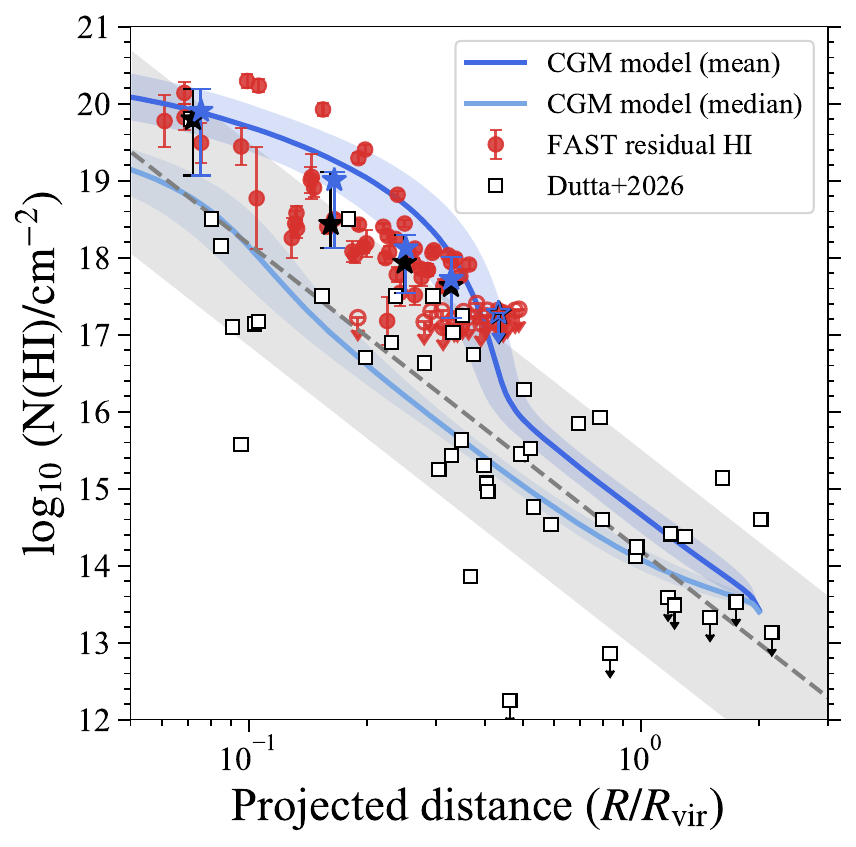}
	\caption{FAST residual $\hi$ gas column density compared with representative low-redshift CGM absorption from Dutta et al.~\cite{Dutta2026} for star-forming galaxies with $\log (M_{*}/{\rm M}_{\odot})=9.5-11.1$. Filled points indicate detections, while open points with arrows indicate 3$\sigma$ upper limits. Blue and black stars represent the mean and median values in radial bins, respectively. Open squares show CGM absorption-line $\hi$ measurements, overlaid with the best-fitting line and its fitted intrinsic scatter. The blue and light blue curves show mean and median profiles of representative photoionization-equilibrium CGM models from Z.~Qu et al. (in preparation), with shaded regions indicating the corresponding 68 per cent confidence intervals. We adopted a virial radius of 235 kpc for NGC 3198 from Karukes et al.~\cite{Karukes2015}.}
	\label{fig:Figure8.pdf}
\end{figure}

$\hi$ absorption-line measurements provide a useful comparison sample for placing our direct FAST $\hi$ emission detections in the low-redshift CGM observations.
We use two complementary comparisons shown in Figure \ref{fig:Figure8.pdf}.
The first is the observed $\hi$ column densities compiled by Dutta et al.~\cite{Dutta2026} using low-$z$ star-forming galaxies with $\log (M_{*}/{\rm M}_{\odot})=9.5-11.1$ from the MUSE Quasar-fields Blind Emitters Survey (MUSEQuBES; \cite{Dutta2024}) and COS-Halos samples \cite{Tumlinson2013}.
The second is a representative photoionization-equilibrium CGM model from Z.~Qu et al. (in preparation) constrained by low-redshift $\hi$ absorption measurements.

Compared with the median profile derived from the measurements of Dutta et al.~\cite{Dutta2026}, the FAST residual $\hi$ detections broadly follow the observed $N_{\rm HI}$--projected distance relation as shown in open squares and dashed line, but preferentially occupy the high-column-density end.
This difference may be partly attributed to the different spatial sampling of the two observational techniques.
Absorption-line measurements probe individual pencil-beam sightlines, with their median profile representing the typical $\hi$ column density.
In contrast, the $\hi$ emission measurements average the $\hi$ column density over a large beam size and naturally tend to have higher values than the median for an inhomogeneous gas distribution, particularly when high-column-density regions dominate the emission within the beam.
In addition, the relatively high $\hi$ content of NGC 3198 may further contribute to the higher observed column densities.

The Z.~Qu et al. (in preparation) model provides a physical interpretation of the CGM $\hi$ column-density radial distribution, rather than an independent empirical relation.
The model assumes photoionization equilibrium with the ultraviolet background, adopting an unattenuated $\hi$ photoionization rate of $\Gamma_{0}=8\times10^{-14}\rm\,s^{-1}$ at $z\approx0.1$--0.2 \cite{Gaikwad2017,Viel2017}, and accounts for halo-scale self-shielding through $\Gamma(r)=\Gamma_0e^{-\tau(r)}$, where the optical depth is integrated through the cool gas out to the outer boundary of the halo. 
The cool-gas density follows $n_{\rm H}(r)=n_{\rm H,0}[(1+(r/r_{\rm core})^2)/(1+(r_{\rm vir}/r_{\rm core})^2)]^{-\alpha/2}$, with $\alpha=2.27$, $n_{\rm H,0}=10^{-4}\,\rm cm^{-3}$, and $r_{\rm core}=0.03\,r_{\rm vir}$. 
The clumpy distribution within the CGM is described by a volume filling factor $f_V$, with a fitted median $\log_{10}f_V\approx-2.44$, assumed to be constant with radius. 
This factor is included in both the self-shielding calculation and the line-of-sight integration of the $\hi$ column density.
In the optically thin regime, the model gives approximately $n_{\rm HI}\propto n_{\rm H}^{2.12}$, whereas at $\log N_{\rm HI}\gtrsim19.5$ the gas becomes self-shielded and the profile flattens, producing a self-shielded core within $\lesssim0.3\,r_{\rm vir}$. 
The model predictions, shown in Figure \ref{fig:Figure8.pdf}, are based on parameters derived from fits to $\sim300$ low-redshift $\hi$ absorption sightlines. 
The model median profile agrees well with the measurements of Dutta et al.~\cite{Dutta2026}.
The FAST residual $\hi$ measurements, which represent beam-averaged column densities, are more appropriately compared with the model-predicted mean profile and show good agreement with it (both shown in blue).
We note that this model is based on statistical constraints from CGM absorption-line measurements rather than being specifically fitted to NGC 3198.

Deep single-dish $\hi$ observations can therefore help bridge the observational gap between resolved $\hi$ emission studies and CGM absorption surveys.
Unlike absorption measurements, which require background sources and sample only limited sightlines, deep $\hi$ emission observations can target arbitrary positions and additionally provide spatial and kinematic information relative to the rotating disk.
Such beam-averaged $\hi$ emission measurements are particularly valuable in an inhomogeneous CGM, where the neutral fraction can increase rapidly as denser gas becomes self-shielded against the ionizing background.
Consequently, a relatively small covering fraction of self-shielded high-density gas may dominate the mean $\hi$ column density, producing a substantial difference between the mean and median profiles.
The consistency of our FAST detections with the model mean profile is compatible with this picture, although it is difficult to directly constrain the covering fraction from the unresolved $\hi$ emission.
Future deeper and higher-resolution $\hi$ observations of a larger sample of nearby galaxies are needed to better detect the transition to the self-shielded region and constrain the covering fraction of self-shielded $\hi$ gas in the CGM.

\section{Conclusions}
\label{sec:conclusions}
We have presented deep FAST ON--OFF $\hi$ spectral observations of NGC 3198, reaching an average rms of $0.12\,{\rm mJy\,beam^{-1}}$, corresponding to a $3\sigma$ column-density sensitivity of $N_{\rm HI}=1.6\times10^{17}\,{\rm cm^{-2}}$ for a line width of 20 ${\rm km\,s^{-1}}$.
We define the residual $\hi$ component as the FAST excess relative to the disk reference derived from beam-convolved HALOGAS, enabling us to study low-column-density $\hi$ gas that may be missed by interferometric observations.
We detected $\hi$ emission in the total FAST spectra of 56 of the 76 sightlines and subsequently studied the low-column-density residual component, including column density, spatial distribution, and kinematics.
Our main results are summarized as follows.

\begin{enumerate}
\item Low-column-density residual $\hi$ emission is detected over a wide range of projected distances and extends to $\sim22'$ ($\sim$85 kpc, or $\sim0.36\,R_{\rm vir}$), beyond the bright $\hi$ disk traced by HALOGAS. 
The residual $\hi$ contribution increases systematically with projected distance, and integrating the fitted elliptical residual profile out to $\sim22'$ gives an approximate residual $\hi$ mass of $\sim10^{9}\,{\rm M}_{\odot}$, corresponding to $\sim10\%$ of the total $\hi$ mass of NGC 3198.
When the bright $\hi$ disk declines rapidly, no obvious sharp break is detected in the beam-averaged total $\hi$ profile over the sampled radial range. 
These results are consistent with a gradual transition from the outer $\hi$ disk into the disk--CGM interface.

\item The residual velocities retain the approaching/receding velocity pattern of the rotating disk, indicating a kinematic connection to NGC 3198.
However, some detections show velocities that deviate from regular disk rotation and have generally smaller velocity offsets from the systemic velocity than the corresponding HALOGAS disk reference, particularly at large projected distances. 
These properties suggest that the low-column-density gas remains associated with the rotating disk but contains a kinematically disturbed fraction that cannot be fully explained by regular disk rotation.

\item The residual $\hi$ detections broadly follow the $N_{\rm HI}$--$R/R_{\rm vir}$ relation traced by low-redshift CGM $\hi$ absorption measurements, but preferentially occupy the upper-$N_{\hi}$ end of the absorption-selected CGM distribution, consistent with the model-predicted mean profile.
This suggests that dense, potentially self-shielded gas may contribute significantly to the observed residual $\hi$ emission.
Deep $\hi$ emission observations therefore provide a complementary view of the CGM distribution, helping to connect resolved $\hi$ disks to the absorption-detected CGM while retaining spatial and kinematic information relative to the host galaxy.

\end{enumerate}
These pilot observations demonstrate that deep FAST $\hi$ emission measurements can extend studies of neutral gas disk into the low-column-density disk--CGM interface that has traditionally been probed mainly through absorption-line observations.
The sensitivity achieved with approximately one hour of on-source integration per pointing shows the feasibility of conducting deep FAST observations toward a larger sample of nearby galaxies, enabling systematic investigations of the distribution and kinematics of low-column-density $\hi$ gas across different galactic properties and environments.
Combining deep FAST observations with complementary interferometric and absorption-line observations will provide a new avenue for investigating gas accretion and recycling processes in the CGM.

%%%%%%%%%%%%%%%%%%%%%%%%%%%%%%%%%%%%%%%%%%%%%%%%%%%%%%%
%%% Acknowledgements. ??§Ý
%%%%%%%%%%%%%%%%%%%%%%%%%%%%%%%%%%%%%%%%%%%%%%%%%%%%%%%
\Acknowledgements{This work is supported by the National Natural Science Foundation of China (NSFC, Grant No. 12588202, 12633004, 12473008, 12233008, and 12573012), the National Key R\&D Program of China (2023YFA1608100, 2025YFF0511003), the Strategic Priority Research Program of the Chinese Academy of Sciences (Grant No. XDB0550200), the Cyrus Chun Ying Tang Foundations, and the 111 Project for ``Observational and Theoretical Research on Dark Matter and Dark Energy'' (B23042).
D.L. acknowledges support from the New Cornerstone Science Foundation and the Guizhou Leading Talent Workstation for Sci-Tech Innovation in Extreme Universe Research.
\newline This work made use of the data from FAST (Five-hundred-meter Aperture Spherical radio Telescope).  FAST is a Chinese national mega-science facility, operated by National Astronomical Observatories, Chinese Academy of Sciences.}

%%%%%%%%%%%%%%%%%%%%%%%%%%%%%%%%%%%%%%%%%%%%%%%%%%%%%%%
%%% Conflict of interest. ????????????
%%%%%%%%%%%%%%%%%%%%%%%%%%%%%%%%%%%%%%%%%%%%%%%%%%%%%%%
\InterestConflict{The authors declare that they have no conflict of interest.}

%%%%%%%%%%%%%%%%%%%%%%%%%%%%%%%%%%%%%%%%%%%%%%%%%%%%%%%
%%% Supplements. ????????, ????
%%%%%%%%%%%%%%%%%%%%%%%%%%%%%%%%%%%%%%%%%%%%%%%%%%%%%%%
%\Supplements{}

%%%%%%%%%%%%%%%%%%%%%%%%%%%%%%%%%%%%%%%%%%%%%%%%%%%%%%%
%%% Reference section. ?¦Ï?????
%%% citation in the content using "some words~\cite{1,2}".
%%% ~ is needed to make the reference number is on the same line with the word before it.
%%%%%%%%%%%%%%%%%%%%%%%%%%%%%%%%%%%%%%%%%%%%%%%%%%%%%%%

\bibliographystyle{scpma}
\bibliography{FAST_NGC3198}

%%%%%%%%%%%%%%%%%%%%%%%%%%%%%%%%%%%%%%%%%%%%%%%%%%%%%%%
%%% Appendix sections. ??????, ????
%%%%%%%%%%%%%%%%%%%%%%%%%%%%%%%%%%%%%%%%%%%%%%%%%%%%%%%
\begin{appendix}
\counterwithin*{figure}{section}
%\section{Name}

%\end{appendix}

%\begin{appendices}
%\section{Appendix}
%\end{appendices}
%\appendix

%\appendix
%\renewcommand{\thesection}{Appendix}

\section{Noise Behavior as a Function of Integration Time}
\label{appendix:noise}

\begin{figure}[H]
	\centering
	\includegraphics[width=1\linewidth]{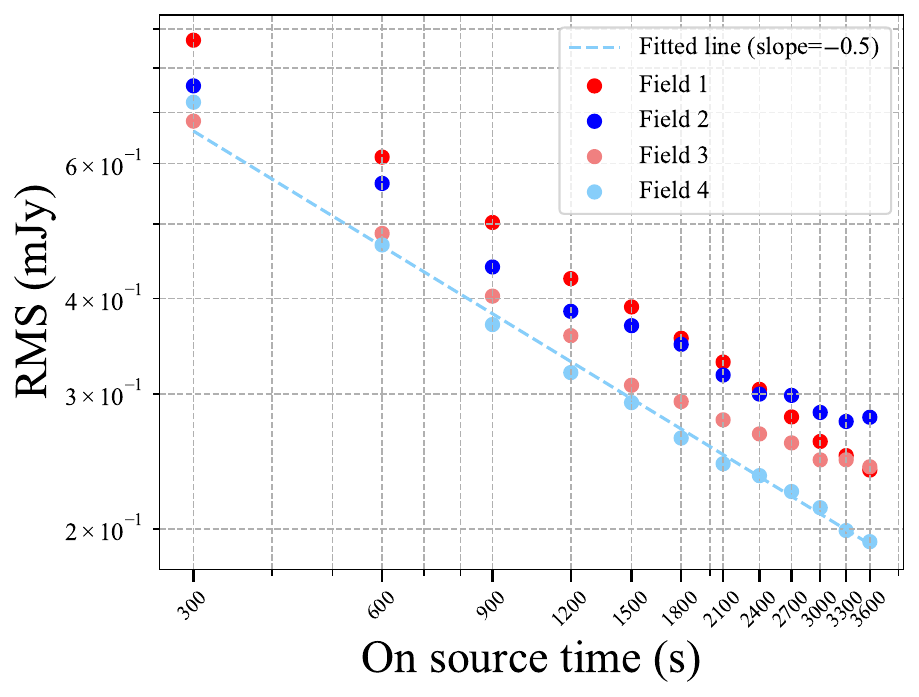}
	\caption{Rms as a function of accumulated on-source integration time for the four FAST fields. The dashed line indicates the expected $t^{-1/2}$ relation normalized to Field 4. }
	\label{fig:FigureA1.pdf}
\end{figure}

This appendix tests whether the 1 hour FAST integrations are limited by random noise or by a fixed systematic floor.
For each field, the 12 observing cycles (600 seconds) were combined incrementally. 
We reduced the accumulated $\hi$ spectra in the same way as for the final spectra, and the rms noise was then measured from line-free velocity channels.
For purely thermal noise, the rms is expected to scale with integration time as
\begin{equation}
\sigma_{\rm rms}(t) \propto t^{-1/2},
\end{equation}
where $t$ is the accumulated on-source integration time. 
Figure \ref{fig:FigureA1.pdf} shows the measured rms as a function of accumulated integration time for the four fields, together with the expected $t^{-1/2}$ relation normalized to Field 4, which has the lowest rms among the four fields.

Overall, Field 4 has the lowest rms and its rms decreases steadily with increasing integration time and broadly follows the expected $t^{-1/2}$ trend. 
Field 1 shows a similar behavior but has a slightly higher rms level, while Fields 2 and 3 show slight deviations from the expected $t^{-1/2}$ trend.
This behavior indicates that, under good observing conditions with stable baselines and no significant RFI (as in Field 4), the spectra are still largely limited by random noise rather than by a systematic noise floor after 1 hour of on-source integration with FAST. 
Small deviations from the ideal trend are expected because of time-variable observing conditions, radio-frequency interference, and imperfect baseline subtraction. 
Nevertheless, deeper FAST integrations would continue to improve the sensitivity to faint, low-column-density $\hi$ emission.

\section{$\hi$ spectra} \label{appendix:spectra}

The $\hi$ spectra obtained for all four fields in this work are shown in this appendix.
Each panel shows the reduced FAST spectrum, the disk reference spectrum constructed from the HALOGAS data after convolution to the appropriate FAST beam and conversion to Jy per FAST beam, and the residual spectrum defined as FAST minus the disk reference.
The green shaded regions mark the velocity intervals of detected sources, while the red shaded regions mark channels excluded because of RFI.

\begin{figure*}[htbp]
	\centering
	\includegraphics[width=0.9\textwidth,height=0.87\textheight,keepaspectratio]{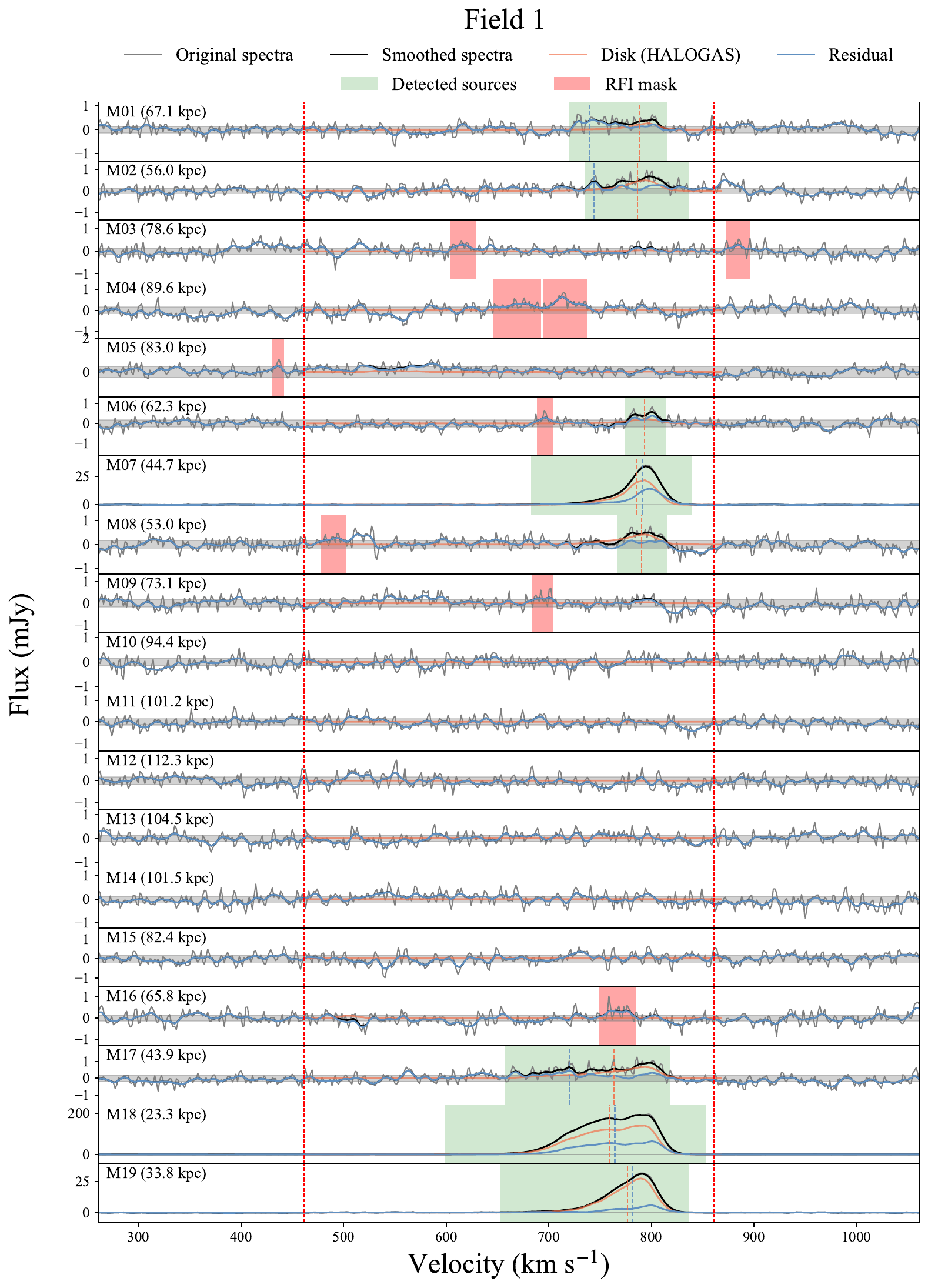}
	\caption{$\hi$ emission spectra for the FAST pointings in Field 1 around NGC 3198. The grey and black curves show the original and smoothed FAST spectra, while the orange and blue curves show the beam-convolved HALOGAS disk reference and residual spectra, respectively. Vertical red dashed lines mark the maximum disk rotation velocities, and orange and blue dashed lines mark the flux-weighted line-of-sight velocities of the disk and residual components. Green and red shaded regions indicate detected sources and RFI, respectively. The projected distance from the galaxy center is given in parentheses.}
	\label{fig:FigureB1.pdf}
\end{figure*}

\begin{figure*}[htbp]
	\centering
	\includegraphics[width=0.9\textwidth,height=0.87\textheight,keepaspectratio]{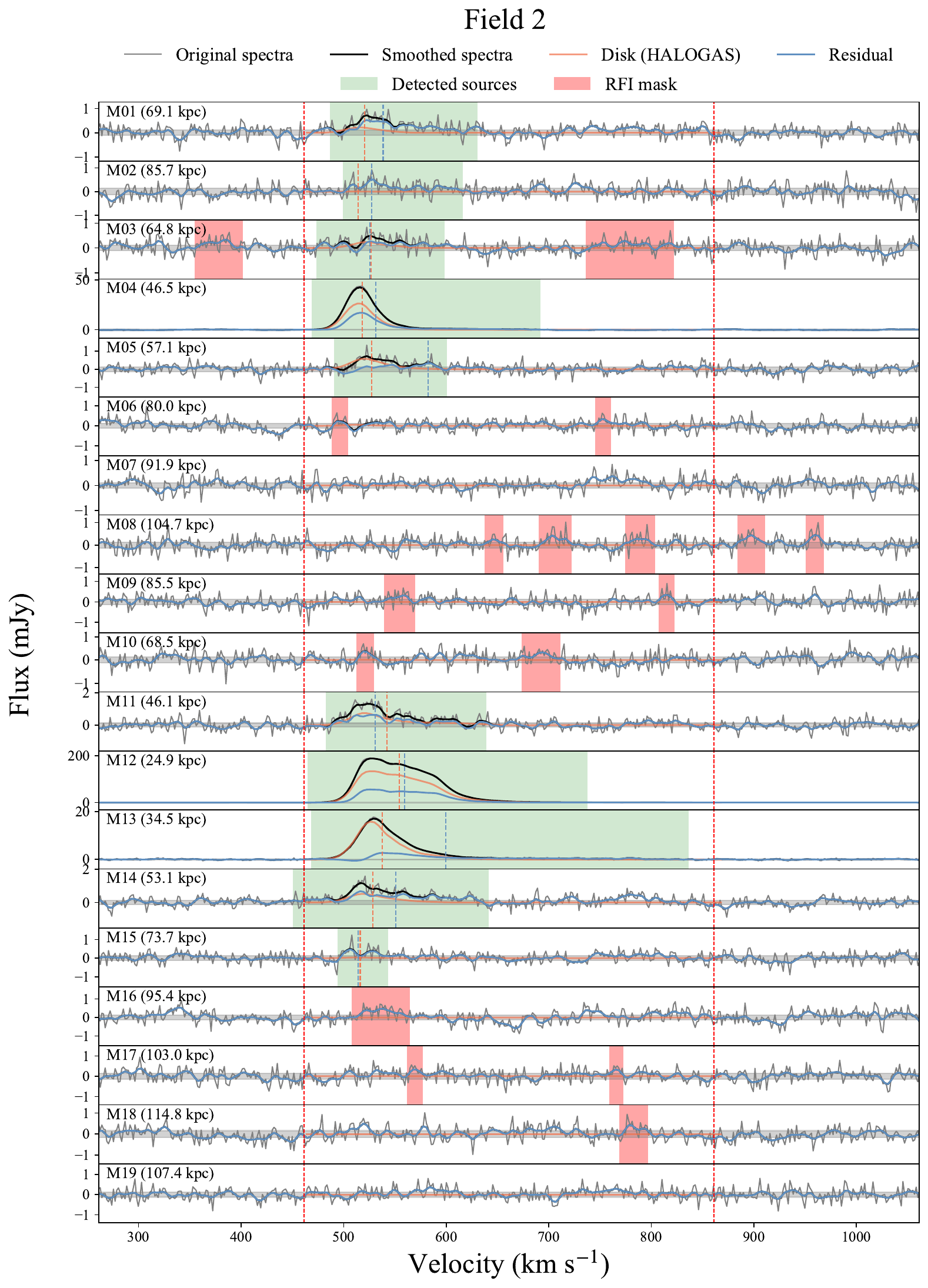}
	\caption{Same as Figure \ref{fig:FigureB1.pdf}, but for Field 2.}
	\label{fig:FigureB2.pdf}
\end{figure*}

\begin{figure*}[htbp]
	\centering
	\includegraphics[width=0.9\textwidth,height=0.87\textheight,keepaspectratio]{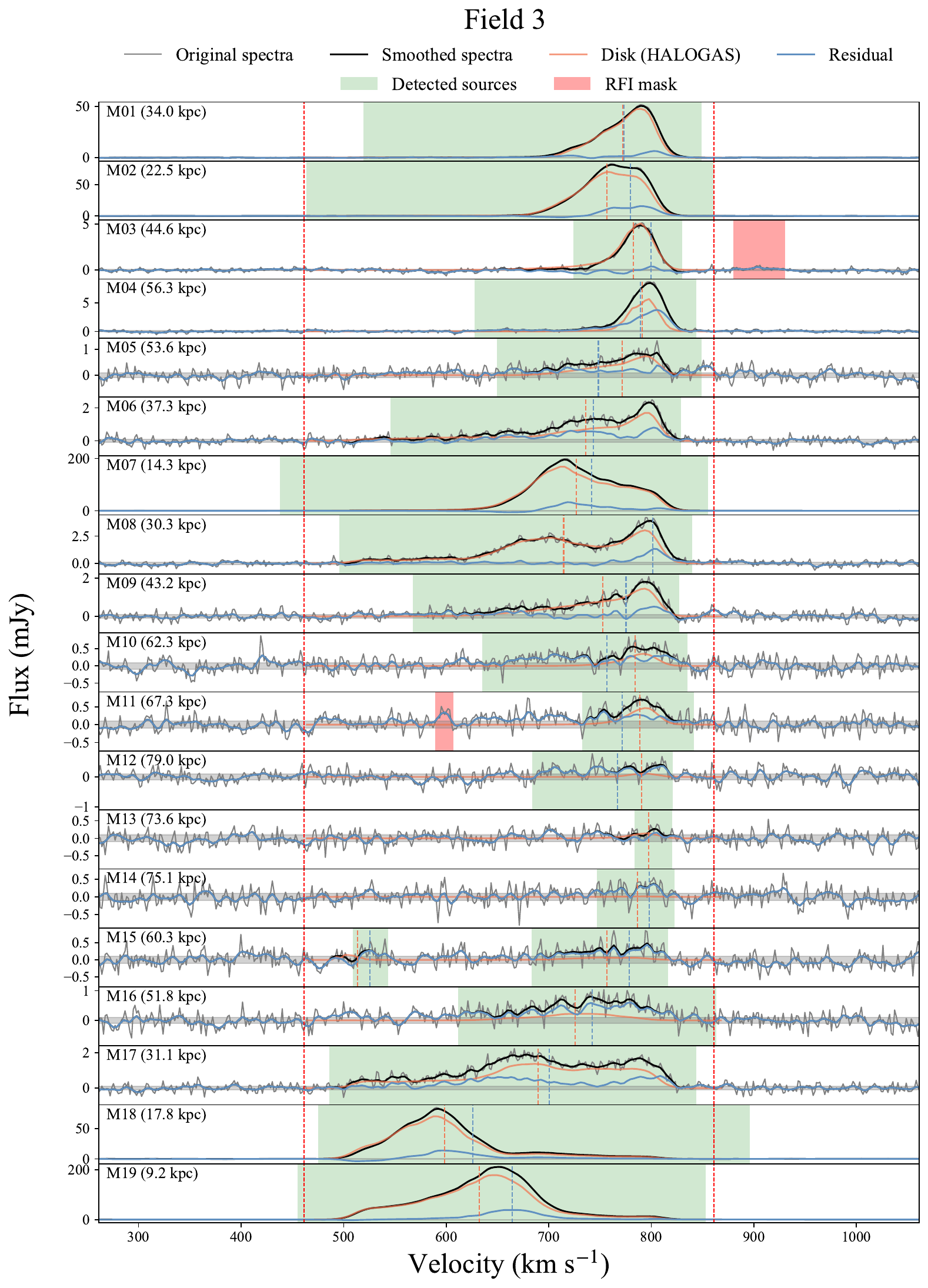}
	\caption{Same as Figure \ref{fig:FigureB1.pdf}, but for Field 3.}
	\label{fig:FigureB3.pdf}
\end{figure*}

\begin{figure*}[htbp]
	\centering
	\includegraphics[width=0.9\textwidth,height=0.87\textheight,keepaspectratio]{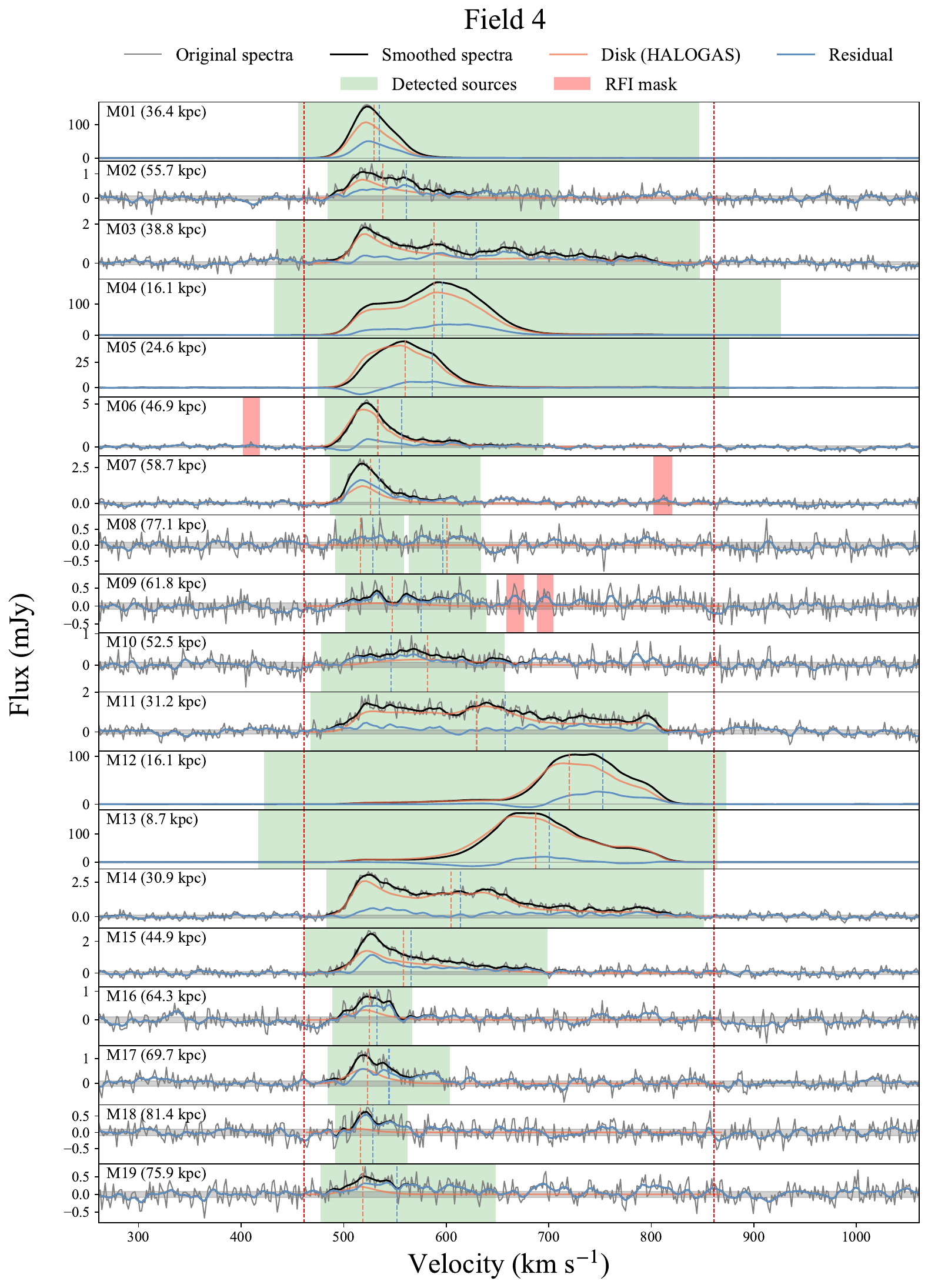}
	\caption{Same as Figure \ref{fig:FigureB1.pdf}, but for Field 4.}
	\label{fig:FigureB4.pdf}
\end{figure*}

\section{Evaluation of Beam Sidelobe Contamination} \label{appendix:sidelobe}

\begin{figure*}[htbp]
	\centering
	\includegraphics[width=0.85\textwidth]{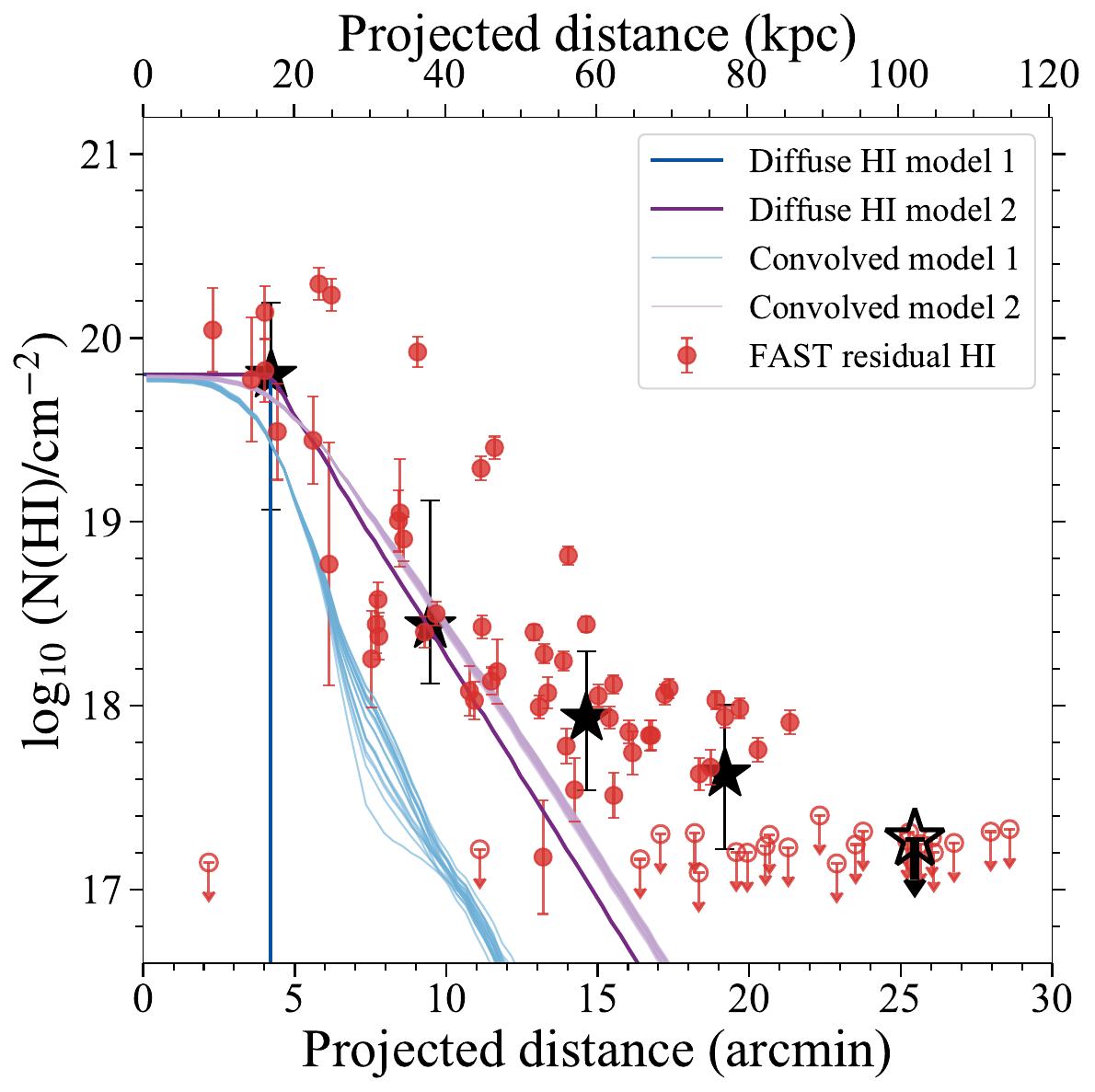}
	\caption{Red filled circles indicate the observed residual $\hi$ detections, while open circles with arrows represent 3$\sigma$ upper limits. Black stars indicate the median residual $\hi$ column densities in radial bins. The blue and purple curves represent two assumed diffuse $\hi$ distributions before beam convolution, while the lighter blue and purple curves show the corresponding radial profiles after convolution with the individual beam responses of all 19 FAST beams.}
	\label{fig:FigureC1.pdf}
\end{figure*}

To test whether the extended residual $\hi$ emission could be contaminated by beam sidelobe responses to high-column-density diffuse $\hi$ emission from the inner regions, we constructed two assumed diffuse $\hi$ distribution models and compared their beam-convolved profiles with the observed residual $\hi$.
These assumed distributions represent a scenario in which all the residual $\hi$ emission in the inner regions comes from high-column-density diffuse gas missed by the interferometric observations, allowing us to assess whether the outer residual $\hi$ detections could be significantly contaminated by the FAST beam response.
In Model 1, the $\hi$ column density is assumed to remain constant, corresponding to the median residual column density in the first radial bin ($\rm \log N(\hi)\sim19.8$), and is truncated at 4\farcm 2, the median radius of this bin.
In Model 2, the column density remains constant within 4\farcm 2 and decreases exponentially beyond this radius, with the profile passing through the median point of the second radial bin.
We separately convolved both models with all 19 FAST beams, and compared the profiles with the detected residual $\hi$.
The results are shown in Figure \ref{fig:FigureC1.pdf}.
Both profiles are below the observed residual emission in the outer regions, indicating that beam responses are insufficient to reproduce the extended outer residual detections. 

\end{appendix}

\end{multicols}
\end{document}